\documentclass[nofootinbib,a4paper,aps,twocolumn,prd,10pt,superscriptaddress]{revtex4}

\usepackage[utf8]{inputenc}
\usepackage[T1]{fontenc}
\usepackage[english]{babel}
\usepackage{lmodern}
\usepackage{microtype}

\usepackage[a4paper,margin=1.5cm]{geometry}

\usepackage{placeins}
\usepackage{natbib}
\usepackage{amsmath}
\usepackage{amsfonts}
\usepackage{tcolorbox}
\usepackage{amssymb}
\usepackage{graphicx}
\usepackage[titletoc]{appendix}
\usepackage{color}
\usepackage{hyperref}
\usepackage{cleveref}
\usepackage{physics}
\usepackage[rightcaption]{sidecap}
\usepackage{subfigure}
\usepackage{comment}
\usepackage{soul}
\usepackage{cancel}
\usepackage{dcolumn}
\usepackage{bm}

\usepackage{array}
\usepackage{ctable}
\usepackage{multirow}
\usepackage{siunitx}
\usepackage{longtable}
\usepackage{tabularx}
\usepackage{booktabs}
\usepackage{float}

\graphicspath{{Graphics/}}

\def\be{\begin{equation}}
\def\ee{\end{equation}}
\def\bea{\begin{eqnarray}}
\def\eea{\end{eqnarray}}

\definecolor{vividviolet}{rgb}{0.62, 0.0, 1.0}
\definecolor{amaranth}{rgb}{0.9, 0.17, 0.31}
\definecolor{palatinateblue}{rgb}{0.15, 0.23, 0.89}
\definecolor{brightpink}{rgb}{1.0, 0.0, 0.5}
\definecolor{cornflowerblue}{rgb}{0.39, 0.58, 0.93}
\definecolor{deepcarminepink}{rgb}{0.94, 0.19, 0.22}
\definecolor{radicalred}{rgb}{1.0, 0.21, 0.37}

\hypersetup{ linktoc=all,
    colorlinks, linkcolor={palatinateblue},
    citecolor={brightpink}, urlcolor={amaranth}
}

\begin{document}


\title{Can peculiar flows drive apparent phantom dark energy?}

\author{Orlando Luongo}
\email{orlando.luongo@unicam.it}
\affiliation{Universit\`a di Camerino, Divisione di Fisica, Via Madonna delle carceri 9, 62032 Camerino, Italy.}
\affiliation{Department of Nanoscale Science and Engineering, University at Albany-SUNY, Albany, New York 12222, USA.}
\affiliation{INFN, Sezione di Perugia, Perugia, 06123, Italy.}
\affiliation{INAF - Osservatorio Astronomico di Brera, Milano, Italy}
\affiliation{Al-Farabi Kazakh National University, Al-Farabi av. 71, 050040 Almaty, Kazakhstan.}

\author{Marco Muccino}
\email{marco.muccino@unicam.it}
\affiliation{Universit\`a di Camerino, Divisione di Fisica, Via Madonna delle carceri 9, 62032 Camerino, Italy.}
\affiliation{Al-Farabi Kazakh National University, Al-Farabi av. 71, 050040 Almaty, Kazakhstan.}
\affiliation{INAF - Catania Astrophysical Observatory, Via S.Sofia 79, 95123 Catania, Italy.}
\affiliation{ICRANet, Piazza della Repubblica 10, 65122 Pescara, Italy.}

\begin{abstract}
We investigate whether the Hubble tension and the departures from the $\Lambda$CDM expansion history can be interpreted in terms of peculiar motions. Within linear perturbation theory, we relate the apparent variation in the Hubble constant $H_0$ to the matter density contrast and the radial peculiar velocity monopole and jointly reconstruct them by means of Gaussian process regression and B\'ezier interpolation, combining DESI baryonic acoustic oscillations, cosmic chronometers, the SH0ES local determination of $H_0$, Cosmicflows-4 radial velocities and K-band luminosity density measurements. Both reconstructions exhibit a narrow peak in the expansion residual at $z\simeq0.1$ and broader departures at intermediate redshifts. We derive the corresponding cosmographic corrections, finding that peculiar motions leave the present deceleration parameter almost unaltered while reducing the local jerk to $\simeq0.72$. Interpreting the reconstructed expansion within a homogeneous cosmological picture, we obtain an apparent dark energy equation of state that crosses the phantom divide several times. Thus, we explore a finite episode of energy conversion between a vacuum component and a relativistic dark fluid, showing that apparent phantom regimes can coexist with a physically nonphantom dark sector. We further discuss the thermodynamic interpretation of this process in terms of latent heat, entropy production and specific heat. Although the proposed conversion does not independently alleviate the Hubble tension, our results suggest that peculiar motions may contribute to the inferred departures from the standard cosmological model.
\end{abstract}

\maketitle
\tableofcontents

\section{Introduction}

The discrepancy between local determinations of the Hubble constant from the distance ladder \cite{2022ApJ...934L...7R} and those inferred from cosmic microwave background (CMB) observations \cite{Planck2018} motivates tests of the homogeneity assumption used to interpret the observed expansion history. Although the discrepancy is commonly interpreted in terms of departures from the standard cosmological model, its physical origin remains unclear \cite{DiValentino:2021izs}. In particular, the possibility that the matter distribution in the nearby Universe contributes to the observed difference deserves further investigation \cite{Luongo:2025iqq}.

A spatially varying matter density can source coherent peculiar motions and hence modify the redshift-distance relation. Accordingly, an observer embedded in an inhomogeneous matter distribution may infer an expansion rate that differs from that of the underlying homogeneous background \cite{Wu:2017fpr}. Local voids and peculiar velocity fields have been extensively investigated in this respect \cite{HoscheitBarger2018,Shanks2019,Kenworthy2019,Haslbauer2020}. Complementary approaches reconstruct the redshift dependence of an effective expansion normalization without initially specifying a void profile \cite{Krishnan2021,Dainotti2021,Xu2024}.

A question that naturally arises is whether the departures from homogeneous expansion are consistent with both the observed peculiar velocity field and the underlying matter distribution \cite{Strauss:1995fz}. In fact, an interpretation of the Hubble tension in terms of local inhomogeneities requires consistency among these three quantities, since they are related through the continuity equation governing the growth of matter perturbations \cite{Courtois:2022mxo}.

Motivated by the above considerations, in this paper we investigate the physical consequences of interpreting the departures from a CMB calibrated expansion history in terms of peculiar motions. To do so, we develop an inverse procedure in which the expansion residuals, radial peculiar velocities and matter density contrasts are reconstructed simultaneously, without prescribing a particular functional form for the local matter distribution.

We adopt two complementary reconstruction methods. The former relies on Gaussian process (GP) regression, in which the three sets of observations are related to a common radial density field through the corresponding linear perturbation equations. The latter employs a global B\'ezier interpolation, providing an analytical representation of the reconstructed quantities. We make use of baryonic acoustic oscillation (BAO) measurements from DESI \cite{2025arXiv250314738D}, cosmic chronometers (CC) \cite{Moresco:2022phi}, the local determination of the Hubble constant from SH0ES \cite{2022ApJ...934L...7R}, radial peculiar velocity measurements from Cosmicflows-4 (CF4) \cite{Tully:2022rbj} and K-band luminosity density estimates \cite{Keenan:2013mfa}. Further, from the reconstructed matter distribution we infer the corresponding gravitational potential.

Our analysis assumes spherical symmetry for the radial monopole, linear evolution of matter perturbations in the growing mode and the distance-redshift relation of the reference cosmological background. Within these approximations, we investigate whether the observed departures from homogeneous expansion admit a consistent interpretation in terms of peculiar motions.

We then examine how such departures affect the reconstruction of the dark energy (DE) equation of state (EoS) when the observed expansion is interpreted within a homogeneous cosmological picture. In particular, we investigate the occurrence of apparent phantom regimes and discuss whether the corresponding crossings of the phantom divide can be associated with the beginning and end of an energy conversion process in the dark sector. To this end, we consider an plausible model of energy transfer between a vacuum component and a relativistic fluid, distinguishing the apparent DE evolution from the physical evolution of the interacting components. We further discuss the thermodynamic conditions under which such a conversion could be associated with latent heat, entropy production and a modification of the thermal response of the dark sector.

The paper is organized as follows. In \ref{sec:obs}, we introduce the expansion observables and derive their relations with the matter density contrast. In \ref{sezione3}, we describe the GP and B\'ezier reconstructions and discuss the numerical results. In Sec.~\ref{sezione4}, we investigate the apparent DE evolution, introduce a phenomenological description of energy conversion in the dark sector and discuss the conditions for its thermodynamic interpretation. Further, we examine the assumptions and limitations of our approach. In Sec.~\ref{sezione6}, we summarize our results and outline future perspectives.

\section{Expansion observables}
\label{sec:obs}

We investigate whether the observed deviations
from the homogeneous expansion history, the radial peculiar velocity field and the matter density contrast inferred from galaxy luminosity measurements can be 
described by a common underlying density perturbation.
The purpose is to test the mutual consistency of the expansion, velocity and density
measurements under a common peculiar flow interpretation.

To this end, we adopt a spherically symmetric matter density profile and establish the relations connecting three observational quantities: the expansion rate residual
$\Delta H_0(z)$, the radial peculiar velocity monopole $v_r(z)$ and the luminosity-density contrast $\delta_K(z)$.
Within linear perturbation theory, these observables can be expressed as different functionals of the same radial matter density contrast at the present epoch, $\delta_0(r)$.
The gravitational potential can subsequently be derived from this reconstructed field through the Poisson equation.

We adopt the flat CMB-calibrated $\Lambda$CDM background, $H(z)=H_0E(z)$,
\begin{subequations}\label{bg}
\begin{align}
E(z)=\sqrt{\Omega_{m0}(1+z)^3+1-\Omega_{m0}},
\end{align}
\end{subequations}
and conventionally set $\Omega_m(z)\equiv\Omega_{m0}(1+z)^3/E^{2}(z)$, giving rise to the usual growth definitions,
\begin{subequations}
\begin{align}
f(z)&\simeq\Omega_m(z)^\gamma,\label{growth}\\
    D(z)&=\exp\left[
-\int_0^z\frac{f(u)}{1+u}\,\dd u
\right],
\label{D}
\end{align}
\end{subequations}
where the linear growth factor is normalized to $D(0)=1$.

Above, according to the Planck satellite results \cite{Planck2018}, $H_0=(67.36\pm0.54)$ km s$^{-1}$ Mpc$^{-1}$,
$\Omega_{m0}=0.3153\pm0.0073$, growth index
$\gamma=0.55$ and sound horizon at the drag epoch
$r_d=(147.09\pm0.26)$ Mpc \cite{Planck2018}.

\subsection{Expansion rate residual}

The first observable quantifies departures of the inferred expansion rate from the reference $\Lambda$CDM background.

Measurements of the Hubble rate $H_{\rm eff}(z)$ can be obtained from $6$ radial DESI-BAO $\Xi(z)=D_H(z)/r_d$ \citep{2025arXiv250314738D}, where $D_H=c/H_{\rm eff}(z)$, together with CC measurements of $H_{\rm eff}(z)=H_{\rm CC}(z)$ at $34$ different redshifts \cite{Moresco:2022phi}.
The corresponding expansion rate residuals are
\begin{equation}
\label{dh}
\Delta H(z)\!=\!H_{\rm eff}(z)- H(z)\!=\!
\begin{cases}
\dfrac{c}{r_d\Xi(z)}-H(z), &\!\text{BAO},\\
H_{\rm CC}(z)-H(z), &\!\text{CC}.
\end{cases}
\end{equation}
At $z=0$, a local distance-ladder constraint is provided by $\Delta H(0)=H_0^{\rm loc}-H_0$, where $H_0^{\rm loc}=(73.04\pm1.04)$ km s$^{-1}$Mpc$^{-1}$ from SH0ES
\cite{2022ApJ...934L...7R}.

To compare these measurements on the same footing, we retain the redshift dependence of the background expansion, so that $H_{\rm eff}(z) \equiv H_0^{\rm eff}(z) E(z)$.
The difference with respect to the reference $\Lambda$CDM background is
\begin{subequations}
\begin{align}
\Delta H(z) &= E(z)\,\Delta H_0(z),\\
\Delta H_0(z) &\equiv H_0^{\rm eff}(z)-H_0.
\label{DeltaH0}
\end{align}
\end{subequations}
The quantity $H_0^{\rm eff}(z)$ is an effective
expansion normalization, not a fundamental Hubble
constant varying with redshift. Accordingly,
$\Delta H_0(z)$ measures the departure of the
inferred expansion history from the
background.

The BAO and CC quantities are inferred within their respective observational frameworks. Their identification with a local expansion departure induced by peculiar flows, introduced below, constitutes a phenomenological assumption that will be tested through the joint reconstruction.

\subsection{Linear light cone density contrast}

The expansion rate residual can be related to matter inhomogeneities through the peculiar velocity field.

In the growing mode of linear perturbation theory, the peculiar velocity $\bm v_{\rm pec}$ is related to the matter density contrast $\delta$ through the continuity equation
\begin{equation}
\nabla_{\bm x}\cdot\bm v_{\rm pec}(\bm x,t)
=-a(t)H(t)f(t)\delta(\bm x,t),
\label{continuity-vpec-delta-inverse}
\end{equation}
where $\bm x$ denotes comoving position.

The perturbation to the local volume expansion rate is given by the velocity divergence as
\begin{equation}
\Delta H_{\rm vol}(\bm x,t)
=\frac{1}{3a(t)}
\nabla_{\bm x}\cdot\bm v_{\rm pec}(\bm x,t).
\label{divvpec-DeltaH}
\end{equation}
Here $\Delta H_{\rm vol}$ represents the perturbation
to the isotropic part of the local expansion scalar.
In a general radial flow, the longitudinal and
transverse expansion rates need not coincide.
We adopt the phenomenological identification
$\Delta H\simeq\Delta H_{\rm vol}$ when relating the observational expansion residual to the peculiar flow monopole.

Combining Eqs.~\eqref{continuity-vpec-delta-inverse} and \eqref{divvpec-DeltaH} then gives
\begin{equation}
\delta(\bm x,t) = -\frac{3}{f(t)}
\frac{\Delta H(\bm x,t)}{H(t)},
\label{delta-from-DeltaH}
\end{equation}
which is a local relation between the matter density contrast and the divergence of the peculiar velocity field.

We now evaluate Eq.~\eqref{delta-from-DeltaH} along the $\Lambda$CDM background past light cone, identifying the position and cosmic time with their corresponding redshift, namely $x=x(z)$ and $t=t(z)$.
Using Eq.~\eqref{DeltaH0}, we obtain
\begin{equation}
\delta_{\rm LC}(z)
=-\frac{3}{f(z)}
\frac{\Delta H_0(z)}{H_0}.
\label{deltaFromDeltaH0}
\end{equation}

To connect the light cone contrast with a radial density field, we assume separable, scale-independent linear growth,
$\delta(r,z)=D(z)\delta_0(r)$, where $\delta_0(r)$ is the present-epoch radial density contrast.
Along the past light cone,
\begin{subequations}
\begin{align}
&\delta_{\rm LC}(z)=D(z)\delta_0[r(z)],\\
&r(z)=c\int_0^z\frac{\dd u}{H_0E(u)},
\label{latent}
\end{align}
\end{subequations}
from which it follows that the expansion rate residual is a linear functional of the underlying density field:
\begin{equation}
\Delta H_0(z)
=-\frac{H_0f(z)D(z)}{3}
\delta_0[r(z)].
\label{opH}
\end{equation}
Eq.~\eqref{opH} provides the first observational operator used in our reconstructions.

An independent constraint on the density field is provided by K-band luminosity-density measurements in 22 redshift slices \cite{Keenan:2013mfa}.
These measurements trace the local matter density contrast through
\begin{equation}
\delta_{K,i}\simeq
\frac{1}{b_K}
\left[\frac{j_K(z_i)}{j_{K,0}}-1\right],
\end{equation}
giving rise to
\begin{align}
\delta_{K,i}\simeq D(z_i)\delta_0[r(z_i)],\label{K}
\end{align}
where $j_{K,0}\simeq5.35\times10^8$
$L_\odot h_{70}$ Mpc$^{-3}$ and $b_K\simeq1$
are assumed.
The reference luminosity density and the bias
are assumed and, therefore, they do not come from directly
measuring the matter monopole.
Nevertheless, the luminosity density data provide an observational constraint on the same local density field that enters Eq.~\eqref{opH}.

Other density estimators, such as galaxy-count
and cluster-deficit measurements
\cite{Wong:2021fvu,Boehringer2020}, can instead probe cumulative or selection-weighted contrasts.
These quantities cannot generally be identified with the local contrast in Eq.~\eqref{K} without an appropriate observational operator and often do not correspond exactly to volume-weighted spherical averages.

\subsection{Radial peculiar flow monopole}

The third observational constraint is supplied
by the radial peculiar velocity field.

Unlike the expansion-rate residual and the local luminosity density contrast, the radial velocity depends on the matter distribution enclosed within the considered radius.
In fact, for a spherically symmetric radial flow, the continuity equation becomes
\begin{equation}
\frac{1}{r^2}
\frac{\partial}{\partial r}
\left(r^2v_r\right)
=-aHf\delta.
\end{equation}
Integrating at fixed cosmic time, and imposing regularity of the radial velocity at the origin, gives
\begin{equation}
v_r(r,z)
=-\frac{a(z)H(z)f(z)}{r^2}
\int_0^r s^2\delta(s,z)\,\dd s.
\label{vr}
\end{equation}
Finally, using the separable growing mode evolution $\delta(s,z)=D(z)\delta_0(s)$ and subsequently evaluating the result along the past light cone, we find
\begin{equation}
v_r(z)=
-\frac{a(z)H(z)f(z)D(z)}{r^2(z)}
\int_0^{r(z)}s^2\delta_0(s)\,\dd s.
\label{opV}
\end{equation}
Eq.~\eqref{opV} constitutes the second
physical operator acting on $\delta_0(r)$ and, unlike Eq.~\eqref{opH}, depends on
an integral of the density profile and therefore probes the enclosed matter distribution.
This difference is important: the expansion rate and luminosity density measurements constrain the density contrast locally, whereas the peculiar velocity measurements constrain its cumulative radial effect.

In general, the observed peculiar velocity also contains angular structure. At a given comoving distance, its radial projection can be decomposed into angular multipoles:
\begin{equation}
v_r(r,\hat{\bm n})=
V_r(r)+\bm V_{\rm bulk}(r)\cdot\hat{\bm n}
+v_r^{(\ell\geq2)}(r,\hat{\bm n}).
\label{vr-multipoles}
\end{equation}
Here $V_r(r)$ denotes the radial monopole,
$\bm V_{\rm bulk}$ the dipolar bulk flow
contribution, whose radial projection depends on the direction $\hat{\bm n}$ and the remaining term contains higher multipoles.
For a full-sky angular average, the dipole and
higher-order multipoles vanish by orthogonality, leaving the radial monopole $V_r(r)$.

The CF4 analysis of Ref.~\citep{Duangchan:2025uzj} reconstructs
the lowest angular modes of the peculiar velocity field, including the radial monopole and the three-dimensional bulk flow. It also provides mean radial flow estimates in non-overlapping spherical shells.
These shell-averaged measurements are used as
observational estimates of the radial monopole
and compared with Eq.~\eqref{opV}.
This identification remains approximate in the presence of incomplete angular coverage or non-uniform observational weighting, which may leave residual contributions from other multipoles.
Finally, the CF4 radial velocities must be
expressed using the same reference $H_0$
adopted in the expansion and density
reconstructions. The rescaling procedure
and its limitations are described in
Appendix~\ref{app:Hi}.

\subsection{Inferences on the gravitational potential}

Once $\delta_0(r)$ has been reconstructed, the
corresponding gravitational potential can
be inferred without introducing an additional
independent observational dataset.

At $z=0$, the Poisson equation in comoving
coordinates, under spherical symmetry, reads
\begin{equation}
\label{poisson}
\frac{1}{r^2}\frac{\dd}{\dd r}
\left(r^2\frac{\dd\Phi_0}{\dd r}\right)
=\frac32\Omega_{m0}H_0^2\delta_0(r).
\end{equation}
Integrating twice, imposing regularity at
the origin and adopting the boundary condition
$\Phi_0(R)=0$, yields
\begin{equation}
\label{phioverc2}
\frac{\Phi_0(r)}{c^2}
=-\frac{3\Omega_{m0}H_0^2}{2c^2}
\int_r^R\frac{\dd u}{u^2}
\int_0^u s^2\delta_0(s)\,\dd s,
\end{equation}
where we choose $R=r(z_{\rm ref})$, with
$z_{\rm ref}=2.5$, to encompass the redshift range of the observational data.
This boundary condition fixes the additive
normalization of the potential. Consequently,
the absolute value of $\Phi_0$ depends on this
choice, whereas its spatial derivatives are
determined by the enclosed density perturbation.

Within scale-independent linear growth,
the gravitational potential evolves as
$D(z)/a(z)$. Its value along the reference
past light cone is therefore
\begin{equation}
\frac{\Phi(z)}{c^2}
=\frac{D(z)}{a(z)}
\frac{\Phi_0[r(z)]}{c^2}.
\end{equation}
Thus, the reconstructed potential combines
the radial matter distribution with its
linear cosmological evolution.

\section{Results of the reconstructions}
\label{sezione3}

Eqs.~\eqref{opH}, \eqref{K} and \eqref{opV} provide three distinct observational constraints on the same underlying density profile $\delta_0(r)$.
This formulation in terms of a common density field provides the basis for the joint GP and B\'ezier reconstructions presented below, enabling us to test whether the observational datasets are mutually compatible within the adopted framework of spherical symmetry and linear growing mode evolution.

\subsection{GP joint reconstruction}

The GP reconstruction combines three sets of observations: i) a local anchor, $6$ radial DESI-BAO measurements, $34$ CC measurements and one high-redshift expansion rate residual constraint ($42$ in total), ii) $14$ CF4 radial flow measurements and iii) $22$ K-band luminosity density measurements.
The high-redshift anchor in i) imposes $\Delta H_0(z_{\rm CMB})=0$ at $z_{\rm CMB}=1089.92$, as a model prior.

We place a zero mean prior on the radial density contrast at the present epoch,
\begin{equation}
\delta_0(r)\sim{\cal G}[0,k(r,r')].
\end{equation}
The joint fit uses a Mat\'ern-$9/2$ kernel expressed in comoving coordinates, in units of Mpc,
\begin{equation}
k(r,r')=\sigma_f^2 e^{-3q}\!\left(\!1+3q+\frac{27q^2}{7}
+\frac{18q^3}{7}+\frac{27q^4}{35}\!\right)\!,
\label{kernel}
\end{equation}
where $q=|r-r'|/\ell$. Here, $\sigma_f$ controls the amplitude of the fluctuations and $\ell$ is the correlation length in Mpc.

{The three observables are linked to the same latent density field $\delta_0(r)$ through Eqs.~\eqref{opH}, \eqref{opV} and \eqref{K}. After discretization, their joint relation reads
\begin{equation}
\mathbf y= 
\begin{pmatrix}
\boldsymbol{\Delta H}_0\\
\mathbf v_r\\
\boldsymbol{\delta}_K
\end{pmatrix}
=\mathcal A \boldsymbol{\delta}_0 + \boldsymbol{\epsilon},
\label{linearGP}
\end{equation}
where $\mathcal A$ is the matrix represents the linear operators and $\boldsymbol{\epsilon}$ the observational noise.
The expansion rate and luminosity-density operators are local, whereas the velocity operator involves a radial integral, evaluated using 24 quadrature nodes per measurement.
Finally, $\boldsymbol{\delta}_0$ contains the latent GP values at the relevant radial nodes.}

Because the latent field follows a Gaussian distribution, the joint data vector is also Gaussian distributed,
$\mathbf y\sim\mathcal N(0,C)$, with covariance matrix
\begin{equation}
C=\mathcal A K_f \mathcal A^{\rm T}+N,
\label{cov}
\end{equation}
where $K_f$ is the covariance matrix of the
latent field.
In our analysis, we adopt a diagonal observational noise covariance matrix $N={\rm diag}(\sigma_i^2)$. This is a working approximation, particularly for overlapping CF4 radial averages and correlated tracer measurements.

The corresponding marginal log-likelihood is
\begin{equation}
\ln{\cal L}=-\frac12\bm y^{\rm T}C^{-1}\bm y
-\frac12\ln\det C-\frac{n}{2}\ln(2\pi),
\label{logL}
\end{equation}
where $n$ is the total number of observations.

The hyperparameters $\sigma_f$ and $\ell$ are determined by maximizing Eq.~\eqref{logL}. For numerical stability, the covariance matrix is diagonally rescaled and its Cholesky decomposition is employed in the evaluation of the marginal likelihood.
The maximization yields
\begin{subequations}
    \begin{align}
&\widehat{\sigma}_f=0.18,\\ 
&\widehat{\ell}=253.87~{\rm Mpc}\,\\ 
&\ln{\cal L}_{\rm max}=-217.05.
\label{fitnumbers}
    \end{align}
\end{subequations}

Once the hyperparameters have been determined, the posterior mean and covariance of the latent density field are computed by conditioning the joint Gaussian distribution on the observations (see Appendix~\ref{app:posterior} for details).
The reconstructed expansion rate residual, peculiar velocity and density contrast are then obtained by applying the corresponding linear operators to the GP posterior.
The light cone gravitational potential $\Phi(z)$ is directly derived  from the same reconstructed density field, without introducing additional fitting parameters.

\begin{figure}
{\hspace{-0.5cm}
\includegraphics[width=1.04\hsize,clip]{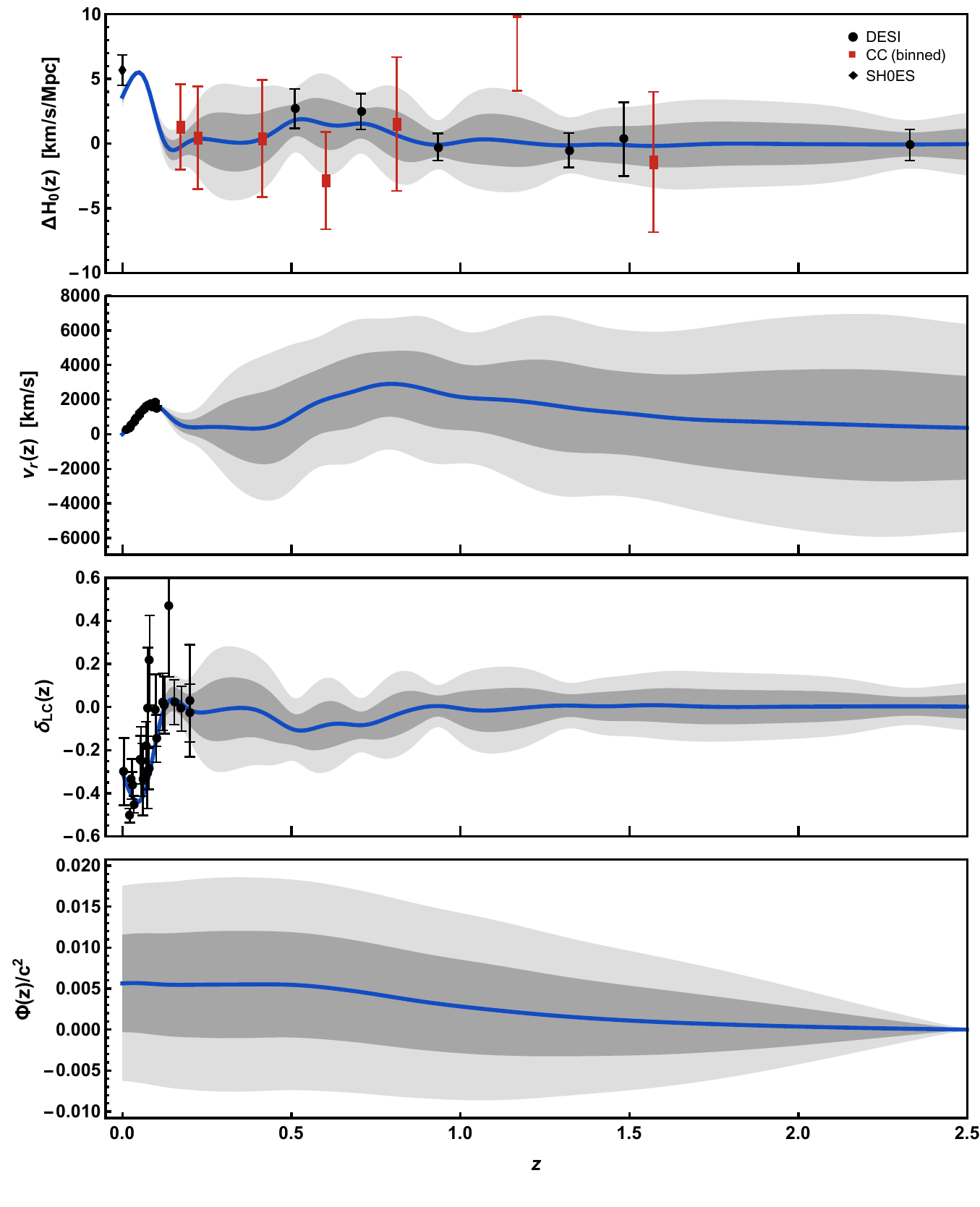}}
\vspace{-0.8cm}
\caption{Joint GP reconstruction (blue curves) with 68\% (dark gray) and 95\% (light gray) bands compared to observations. First panel: DESI-BAO, binned CC and SH0ES data of $\Delta H_0(z)$ with errors (see legend). Second panel: rescaled CF4 $v_r(z)$ data. Third panel: local density contrasts $\delta_{\rm LC}(z)$ obtained from K-band luminosity density measurements. Fourth panel: gravitational potential $\Phi(z)/c^2$ along the light cone.}
\label{1}
\end{figure}

Figure~\ref{1} displays the joint GP reconstruction (with 68\% and 95\% bands) of the expansion rate residuals $\Delta H_0(z)$, the radial monopole $v_r(z)$, the local light cone contrast $\delta_{\rm LC}(z)$ and the corresponding light cone gravitational potential $\Phi(z)$, all compared with the observational datasets.
CC points are binned only for display (see Appendix~\ref{app:cc_binning} for details), while the analysis accounts for the full dataset.
The reconstructed $\Delta H_0(z)$ shows a narrow peak at $z\simeq 0.1$ and broader features around $z\simeq0.4$-$0.8$, consistent with the bump found in Ref.~\cite{GuptaChoudhury:2026gsl}.
These features, slightly shifted in redshift, are also found in $v_r(z)$: at $\simeq0.15$, driven by the CF4 data, and at $\simeq0.5$-$1.2$, inferred from $\Delta H_0(z)$.
The reconstructed $\delta_{\rm LC}(z)$ reproduces the underdensity at $z\simeq0$ and the rise up to $z\simeq0.2$. The oscillatory behavior at $z>0.2$ is consistent with $\delta_{\rm LC}(z)\approx0$ within the uncertainties.
The reconstructed $\Phi(z)/c^2$ reaches a value $\simeq5\times10^{-3}$ around $z\simeq0.5$ - $0.6$. Although this amplitude is relatively large, it still satisfies the weak-field condition $|\Phi|/c^2\ll1$.

\subsection{Global B\'ezier interpolation}
\label{sec:bezier_reconstruction}

As an alternative to GP regression, we reconstruct $\delta_0$ using a single global B\'ezier polynomial of degree $n$,
\begin{equation}
 \delta_0^{(n)}(z)=\sum_{k=0}^{n} b_k \binom{n}{k}y^k(z)[1-y(z)]^{n-k},
 \label{bezier_density}
\end{equation}
where $y(z)=(z/z_{\rm CMB})[(1+z_{\rm CMB})/(1+z)]$ is such that $y(0)=0$ and $y(z_{\rm CMB})=1$.
The Bernstein coefficients $b_k$ \textbf{must} satisfy the following conditions:
\begin{itemize}
\item[1)] $b_1=b_0$, to ensure regularity of a spherically symmetric density profile
at the origin, $d\delta_0/dr|_{r=0}=0$;
\item[2)] $b_{n-1}=b_n=0$, such that both $\delta_0$ and its first derivative with respect to $x$ vanish at $z_{\rm CMB}$.
\end{itemize}
The resulting expansion consists of $n-2$ independent coefficients, collected in a vector $\boldsymbol\theta$ such that
\begin{equation}
 \mathbf b=\mathbf T_n\boldsymbol\theta,
 \qquad \delta_0^{(n)}(z)=\mathbf q_n(z)^{\mathsf T}
 \boldsymbol\theta,
 \label{bezier_freebasis}
\end{equation}
where $\mathbf T_n$ implements the conditions 1) and 2) exactly and $\mathbf q_n(z)=\mathbf T_n^{\mathsf T}\mathbf B_n(z)$ is the reduced Bernstein basis.

For a fixed $n$, the coefficients are estimated by weighted least squares with regularization coefficients $\lambda_{\rm c}$ and $\lambda_{\rm v}$ that control the suppression of polynomial oscillations (curvature) and extended density perturbations (volume), respectively.
These coefficients enter the regularized least-squares problem as non-negative hyperparameters determined through cross validation.

Denoting the concatenated data vector by $\mathbf y$ and the diagonal inverse-variance matrix by $\mathbf W$, the observational predictions are linear in $\boldsymbol\theta$ and can be written as
\begin{equation}
g_i^{\rm th}(z_i)
=\mathbf{\tilde b}_{g_i}(z_i)^{\mathsf T}\boldsymbol\theta,
\qquad
(\mathbf X_n)_{i,:}
=\mathbf{\tilde q}_{g_i}(z_i)^{\mathsf T},
\end{equation}
where $\mathbf{\tilde q}_{g_i}$ represents the appropriate observational
operator acting on the reduced Bernstein basis.
The design matrix
$\mathbf X_n\in\mathbb{R}^{N\times(n-2)}$ therefore combines the expansion rate residuals, peculiar velocities and light cone density contrasts, with $N$ denoting the total number of observations.
We thus minimize the regularized objective function
\begin{equation}
\mathcal F_n(\boldsymbol\theta)=
\bigl\|\sqrt{\mathbf W}(\mathbf X_n\boldsymbol\theta-\mathbf y)\bigr\|_2^2+
\lambda_{\rm c}\bigl\|\mathbf L_n\boldsymbol\theta\bigr\|_2^2+ \lambda_{\rm v} \boldsymbol\theta^{\mathsf T}
\mathbf{\tilde B}_n\boldsymbol\theta.
\label{bezier_objective}
\end{equation}
The curvature regularization matrix is defined as $\mathbf L_n=\mathbf D_2\mathbf T_n$, where $\mathbf D_2$ is the second-difference operator acting on the full Bernstein coefficient vector,
\begin{equation}
(\mathbf D_2\mathbf b)_k = b_{k+2}-2b_{k+1}+b_k
\ ,\ 
k=0,\ldots,n-2.
\end{equation}
The symmetric and positive semidefinite volume regularization matrix is defined as
\begin{equation}
\mathbf{\tilde B}_n=
\frac{3}{r^3(z_{\rm CMB})}
\int_0^{r(z_{\rm CMB})}
r^2\,
\mathbf{\tilde b}_n[z(r)]
\mathbf{\tilde b}_n[z(r)]^{\mathsf T}\,dr,
\label{bezier_Qmatrix}
\end{equation}
consequently,
$\boldsymbol\theta^{\mathsf T}\mathbf{\tilde B}_n
\boldsymbol\theta$ represents the volume-averaged squared density contrast.

In terms of
$\mathbf X_w=\mathbf W^{1/2}\mathbf X_n$ and
$\mathbf y_w=\mathbf W^{1/2}\mathbf y$, the augmented system is
\begin{equation}
A_n\boldsymbol\theta =
\begin{pmatrix} 
\mathbf X_w\\ 
\sqrt{\lambda_{\rm c}}\,\mathbf L_n\\
\sqrt{\lambda_{\rm v}}\,\mathbf L_{\rm v}
\end{pmatrix}
\boldsymbol\theta\simeq
\begin{pmatrix}
\mathbf y_w\\
\mathbf 0\\
\mathbf 0
\end{pmatrix},
\label{bezier_augmented}
\end{equation}
where $\mathbf L_{\rm v}$ is obtained from the decomposition
$\mathbf L_{\rm v}^{\mathsf T}\mathbf L_{\rm v} =\mathbf{\tilde B}_n$.

For fixed $(n,\lambda_{\rm c},\lambda_{\rm v})$, the coefficient covariance is propagated from the linear estimator as
\begin{subequations}
    \begin{align}
&\mathbf J_n = \mathbf A_n^{+}
\begin{pmatrix}
\mathbf I_N\\
\mathbf 0
\end{pmatrix},\\
&\sigma_g^2(z) =
\mathbf{\tilde b}_g(z)^{\mathsf T}
\mathbf (\mathbf J_n\mathbf J_n^{\mathsf T})\mathbf{\tilde b}_g(z).
\label{bezier_covariance}
    \end{align}
\end{subequations}
where $\mathbf A_n^+$ denotes the Moore-Penrose pseudoinverse of the augmented design matrix. For any reconstructed observable $g(z)=\mathbf{\tilde b}_g(z)^{\mathsf T}\boldsymbol\theta$,
the vector $\mathbf{\tilde b}_g(z)$ is obtained by applying the corresponding linear physical operator to the reduced Bernstein basis.

In our analysis, we consider $n\in\{4,5,\ldots,16\}$ and examine the performance of each polynomial degree according to several selection criteria. Values $n\geq 11$ pass the tests and, consequently, the data do not establish a unique polynomial order from this scan alone.
However, based on the criteria detailed in Appendix~\ref{app:degree}, we adopt $n=12$.
\begin{figure}
{\hspace{-0.5cm}
\includegraphics[width=1.04\hsize,clip]{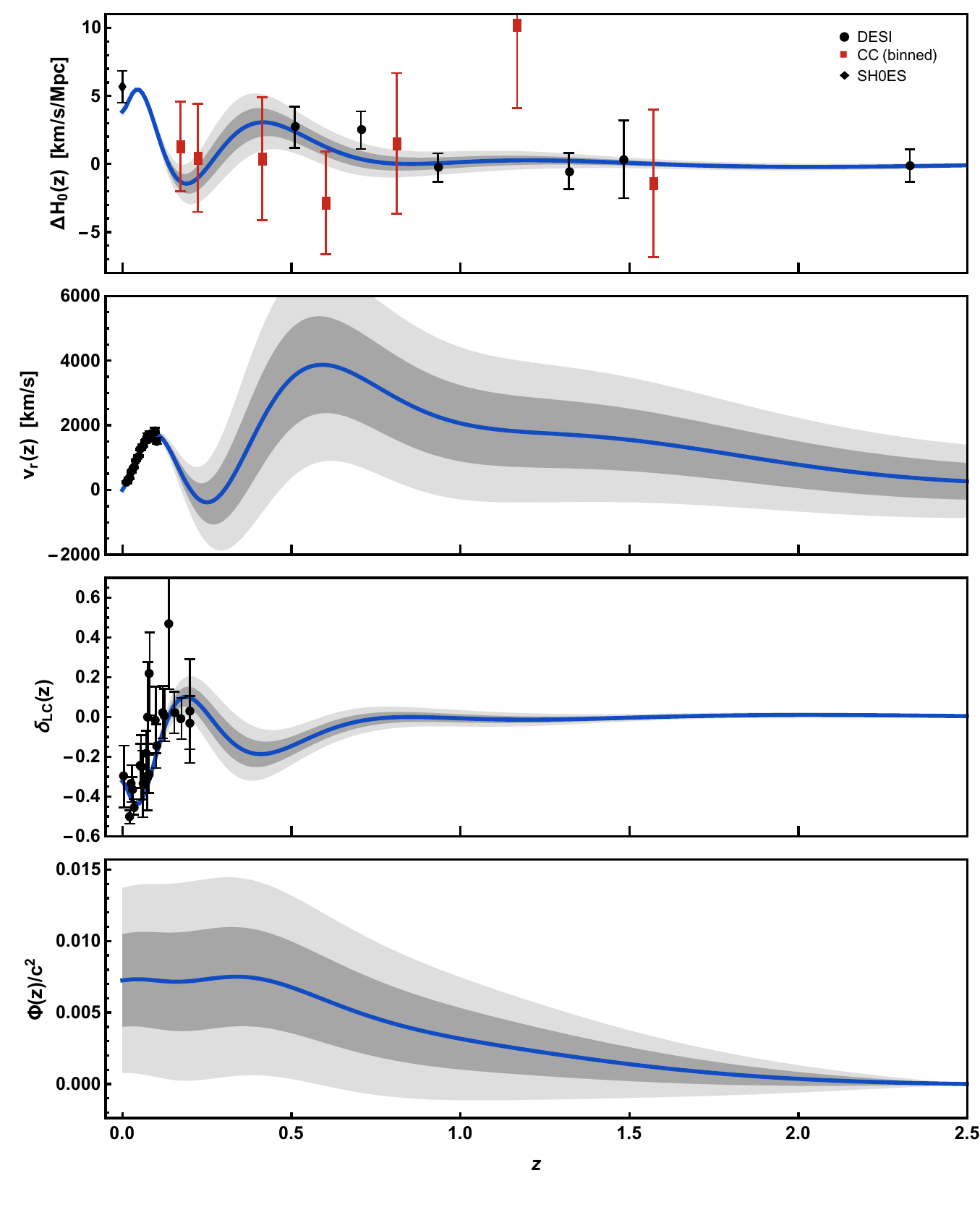}}
\vspace{-0.8cm}
\caption{Global B\'ezier interpolation of $\Delta H_0(z)$, $v_r(z)$,  $\delta_{\rm LC}(z)$ and reconstruction of $\Phi(z)$. Symbols and color code are the same as in Fig.~\ref{1}.}
\label{2}
\end{figure}

Figure~\ref{2} displays the global B\'ezier interpolation with 68\% and 95\% bands. To facilitate comparison, we adopt the same symbols, ranges and datasets as in Fig.~\ref{1}.
In general, the reconstructed uncertainties are smaller than those obtained from the GP reconstruction. In this case as well, $\Delta H_0(z)$ shows the narrow peak at $z\simeq 0.1$ and a single, more prominent and broader peak at $z\simeq0.4$, in closer agreement with Ref.~\cite{GuptaChoudhury:2026gsl}.
This second peak is accompanied by a broad maximum in $v_r(z)$ at $\simeq0.6$ and an underdensity in $\delta_{\rm LC}(z)$ at $z\simeq0.4$.
Again, the reconstructed $\Phi(z)/c^2$ satisfies the weak-field condition and reaches a value $\simeq 7\times10^{-3}$ up to $z\simeq0.4$, before rapidly decreasing at larger redshifts.

\subsection{Cosmography with velocity reconstructions}
\label{sec:velocity_cosmography}

We investigate whether the reconstructed $v_r(z)$ field induces deviations of the present epoch deceleration and jerk parameters from their homogeneous background values.

{The radial velocity field can be expressed as
$v_r(r,t)$, where $r$ is the comoving radial coordinate and $t$ is cosmic time. 
By meas of Eq.~\eqref{vr}, we exploiting the separability of the spatial and temporal dependence,
\begin{subequations}
\begin{align}
v_r(r,t)&=\mathcal S(t)v_{r,0}(r),\\
\mathcal S(t)&=a(t)H(t)f(t)D(t) H_0^{-1}f_0^{-1},
\label{cosmo_velocity_scaling}
\end{align}
\end{subequations}
where $v_{r,0}(r)=v_r(r,t_0)$ is the radial velocity field at the present epoch and 
$f_0=f(t_0)$, $a(t_0)=D(t_0)=1$.}

{The reconstructed velocity $v_r(z)$ corresponds to the field evaluated along the background past light cone, namely $r=r(z)$ and $t=t(z)$. Therefore,
\begin{equation}
v_r(z)= v_{r,0}(z)\mathcal S(z),
\end{equation}
which allows us to recover the present epoch radial velocity profile from the light cone reconstruction.}

{Under spherical symmetry, the local volume expansion rate is given by the average of the longitudinal and
transverse expansion rates,
\begin{equation}
H_v(r,t)=\frac{H_\parallel(r,t)+2H_\perp(r,t)}{3}.
\end{equation}
First order in peculiar velocity perturbation provides
\begin{equation}
H_v(r,t)=H(t)+\frac{1}{3a(t)}
\left[
\frac{\partial v_r(r,t)}{\partial r}
+\frac{2v_r(r,t)}{r}
\right].
\label{cosmo_volume_H}
\end{equation}
where all spatial derivatives are evaluated at fixed cosmic time.
Introducing the dimensionless divergence,
\begin{equation}
\Delta(r)\equiv
\frac{1}{3H_0r^2}
\frac{d}{dr}\left[r^2v_{r,0}(r)\right],
\label{cosmo_Xi}
\end{equation}
and using Eq.~\eqref{cosmo_velocity_scaling},
we obtain
\begin{subequations}
\label{cosmo_HV_factorized}
\begin{align}
H_v(r,t)&=H(t)\left[1+G(t)\Delta(r)\right],\\
G(t)&=f(t)D(t)f_0^{-1},
\end{align}
\end{subequations}
implying that $G(t_0)=1$ and
$H_{v,0}(r)=H_0[1+\Delta(r)]$.
Regularity at the origin requires
$v_{r,0}(r)\propto r$ as $r\to0$, ensuring
that $\Delta(0)$ remains finite.}

Introducing $\dot a_v(r,t)/a_v(r,t)=H_v(r,t)$, where $a_v(r,t)$ is a local effective scale factor along matter-flow worldlines, the deceleration and jerk parameters \cite{Luongo2011Cosmography,Aviles2012Cosmography,Gruber2014Pade,Dunsby2016Cosmography,ChavanSen2025PhaseSpace} read
\begin{subequations}
\label{cosmo_qj_definitions}
    \begin{align}
 q_v&=-1-\frac{\dot H_v}{H_v^2},\\
 j_v&=1+3\frac{\dot H_v}{H_v^2}
 +\frac{\ddot H_v}{H_v^3},
    \end{align}
\end{subequations}
where the dots denote, at linear order, temporal derivatives $d/dt=H d/d\ln a$ evaluated at fixed background comoving radii.
Let a prime denote $d/d\ln a$. Retaining terms up to $\mathcal O[G(z)\Delta(z)]$,
Eqs.~\eqref{cosmo_HV_factorized} and
\eqref{cosmo_qj_definitions} yield
\begin{subequations}
\begin{align}
q_v(r,z)&=q(z)\!+\!G(z)\Delta(r)\{[\ln H(z)]^\prime\!-\![\ln G(z)]^\prime\},
\label{cosmo_q_general}\\
j_v(r,z)&=j(z)\!+\!G(z)\Delta(r)\,\mathcal J(z),
\label{cosmo_j_general}
\end{align}
\end{subequations}
where
\begin{subequations}
\begin{align}
\label{cosmo_bg_qj}
q(z)&=-1-[\ln H(z)]^\prime,\\
 \label{cosmo_jerk_coefficient}
j(z)&=q(z)+2q^2(z)+[\ln H(z)]^{\prime\prime},\\ 
\nonumber
\mathcal J(z)&=-1-2j(z)-3q(z)\{[\ln G(z)]^\prime+1\}+\\
&\quad \{[\ln G(z)]^\prime\}^2+[\ln G(z)]^{\prime\prime}.
\end{align}
\end{subequations}

\begin{table*}[t]
\centering
\caption{Deceleration and jerk parameters reconstructed from the GP and B\'ezier velocity monopole. Shell estimates refer to
$z_{\min}\leq z\leq z_{\max}$, while cumulative estimates refer to $0\leq z\leq z_{\max}$. Here, $1\sigma$
uncertainties are reported.}
\label{tab:shell_cumulative_cosmography}
\begingroup
\scriptsize
\setlength{\tabcolsep}{13pt}
\begin{tabular}{lcclcccc}
\toprule
Bump & \multicolumn{2}{c}{Redshift bin} & &
\multicolumn{2}{c}{Shell average} &
\multicolumn{2}{c}{Cumulative} \\
& $z_{\min}$ & $z_{\max}$ & Method &
$q_{v,0}$ & $j_{v,0}$ & $q_{v,0}$ & $j_{v,0}$ \\
\midrule
First & 0.00 & 0.05 & GP
& $-0.517\pm0.009$ & $0.717\pm0.018$
& $-0.517\pm0.009$ & $0.717\pm0.018$ \\
& & & B\'ezier
& $-0.517\pm0.009$ & $0.717\pm0.018$
& $-0.517\pm0.009$ & $0.717\pm0.018$ \\

& 0.05 & 0.10 & GP
& $-0.520\pm0.009$ & $0.800\pm0.016$
& $-0.520\pm0.009$ & $0.789\pm0.016$ \\
& & & B\'ezier
& $-0.520\pm0.009$ & $0.793\pm0.016$
& $-0.520\pm0.009$ & $0.783\pm0.016$ \\

& 0.10 & 0.15 & GP
& $-0.527\pm0.011$ & $0.992\pm0.032$
& $-0.525\pm0.010$ & $0.930\pm0.023$ \\
& & & B\'ezier
& $-0.526\pm0.011$ & $0.971\pm0.022$
& $-0.524\pm0.010$ & $0.913\pm0.017$ \\

& 0.15 & 0.20 & GP
& $-0.527\pm0.011$ & $1.009\pm0.052$
& $-0.526\pm0.011$ & $0.974\pm0.028$ \\
& & & B\'ezier
& $-0.529\pm0.012$ & $1.065\pm0.044$
& $-0.527\pm0.011$ & $0.998\pm0.024$ \\

& 0.20 & 0.30 & GP
& $-0.527\pm0.011$ & $0.986\pm0.089$
& $-0.526\pm0.011$ & $0.982\pm0.060$ \\
& & & B\'ezier
& $-0.527\pm0.011$ & $1.003\pm0.061$
& $-0.527\pm0.011$ & $1.001\pm0.041$ \\

Second & 0.30 & 0.40 & GP
& $-0.527\pm0.012$ & $0.994\pm0.139$
& $-0.527\pm0.011$ & $0.989\pm0.070$ \\
& & & B\'ezier
& $-0.523\pm0.011$ & $0.879\pm0.096$
& $-0.525\pm0.011$ & $0.935\pm0.049$ \\

& 0.40 & 0.50 & GP
& $-0.525\pm0.012$ & $0.951\pm0.163$
& $-0.526\pm0.011$ & $0.972\pm0.061$ \\
& & & B\'ezier
& $-0.522\pm0.011$ & $0.858\pm0.118$
& $-0.524\pm0.010$ & $0.901\pm0.046$ \\

& 0.50 & 0.60 & GP
& $-0.524\pm0.012$ & $0.913\pm0.165$
& $-0.525\pm0.011$ & $0.950\pm0.050$ \\
& & & B\'ezier
& $-0.524\pm0.011$ & $0.908\pm0.127$
& $-0.524\pm0.010$ & $0.903\pm0.041$ \\

& 0.60 & 0.70 & GP
& $-0.525\pm0.012$ & $0.927\pm0.179$
& $-0.525\pm0.012$ & $0.943\pm0.049$ \\
& & & B\'ezier
& $-0.526\pm0.012$ & $0.961\pm0.129$
& $-0.524\pm0.010$ & $0.922\pm0.036$ \\

& 0.70 & 1.00 & GP
& $-0.526\pm0.011$ & $0.976\pm0.074$
& $-0.526\pm0.011$ & $0.962\pm0.040$ \\
& & & B\'ezier
& $-0.527\pm0.011$ & $0.996\pm0.048$
& $-0.526\pm0.011$ & $0.963\pm0.027$ \\
\bottomrule
\end{tabular}
\endgroup
\end{table*}

For the flat $\Lambda$CDM background (see Sec.~\ref{sec:obs}), one has
\begin{subequations}
\begin{align}
[\ln H(z)]^\prime&=-\frac32\Omega_m(z),\\
[\ln H(z)]^{\prime\prime}&=\frac92\Omega_m(z)\left[1-\Omega_m(z)\right],\\
[\ln G(z)]^\prime&=f(z)-3\gamma\left[1-\Omega_m(z)\right],\\
[\ln G(z)]^{\prime\prime}&=-3\gamma[1-\Omega_m(z)][f(z)+3\Omega_m(z)],
\end{align}
\end{subequations}
with the background deceleration $
q(z)=3\Omega_m(z)/2-1$ and jerk $j(z)=1$.
At the present epoch, using $\Omega_{m0}$ and $\gamma$ values compatible with CMB results, we obtain
\begin{subequations}
\label{cosmo_qj_today}
\begin{align}
q_{v,0}(r)& = -0.527 + 0.127\Delta(r),\\
j_{v,0}(r)& = 1 - 3.675\Delta(r).
\end{align}
\end{subequations}
Thus, a positive local velocity divergence reduces the jerk below its $\Lambda$CDM background value while shifting the deceleration parameter by a much smaller amount.

The shifts in Eqs.~\eqref{cosmo_qj_today} can be evaluated in redshift bins $[z_i,z_{i+1})$ corresponding to spherical shells between present epoch comoving radii, $r_i=r(z_i)$ and $r_{i+1}=r(z_{i+1})$.
Hence, the average of $\Delta$ over a spherical shell is
\begin{equation}
\overline\Delta_{i,i+1}=\frac{3}{r_{i+1}^3-r_i^3} \int_{r_i}^{r_{i+1}}\Delta(r)r^2\,dr.
\label{cosmo_Xi_volume_average}
\end{equation}
Using Eq.~\eqref{cosmo_Xi}, Eq.~\eqref{cosmo_Xi_volume_average} becomes
\begin{equation}
\overline\Delta_{i,i+1}=
\frac{r_{i+1}^2v_{r,0}(r_{i+1})-r_i^2v_{r,0}(r_i)}{H_0(r_{i+1}^3-r_i^3)},
\label{cosmo_Xi_shell}
\end{equation}
leading to the shell-averaged cosmographic parameters
\begin{subequations}
\label{cosmo_qj_shell}
\begin{align}
\overline q_{v,0}^{i}&=-0.527 + 0.127\overline\Delta_{i,i+1},\\
\overline j_{v,0}^{i}&=1- 3.675\overline\Delta_{i,i+1}.
\end{align}
\end{subequations}

\begin{figure*}
\includegraphics[width=.99\hsize,clip]{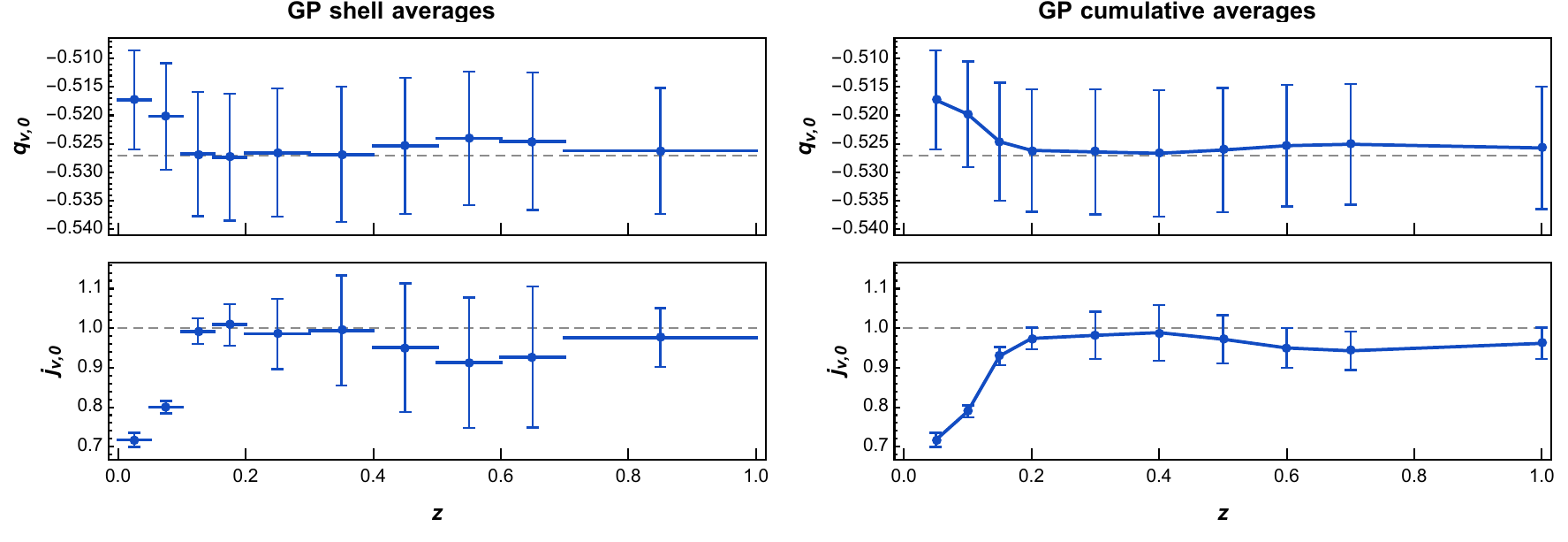}
\includegraphics[width=.99\hsize,clip]{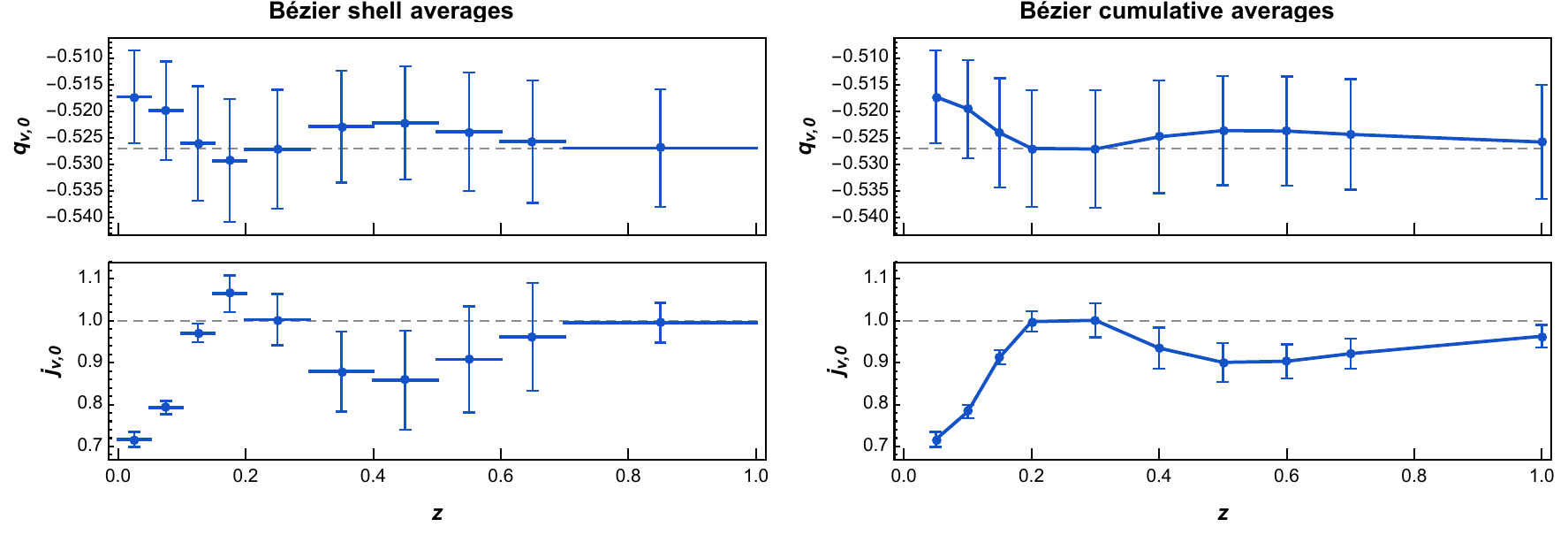}
\vspace{-0.5cm}
\caption{Local kinematic deceleration $q_{v,0}(z)$ and jerk $q_{v,0}(z)$ parameters. Top panels: shell-averaged (left) and cumulative (right) estimates from the GP reconstruction. Bottom panels: shell-averaged (left) and cumulative (right) estimates from the B\'ezier reconstruction. The dashed gray lines indicate the $\Lambda$CDM reference values.}
\label{3}
\end{figure*}

For cumulative spherical volumes, imposing $z_i=0$ and $r_i=0$ and substituting $r_{i+1}\rightarrow r_i$, we obtain
\begin{equation}
\overline\Delta_{<i} = \frac{v_{r,0}(r_i)}{H_0 r_i},
\label{cosmo_Xi_cumulative}
\end{equation}
and using the relations given in Eqs.~\eqref{cosmo_qj_shell}, we find
\begin{subequations}
\label{cosmo_qj_cumul}
\begin{align}
\overline q_{v,0}^{<i}&=-0.527 + 0.127\overline\Delta_{<i},\\
\overline j_{v,0}^{<i}&=1- 3.675\overline\Delta_{<i}.
\end{align}
\end{subequations}
In general, cumulative estimates are smoother but correlated by construction. Non-overlapping shells allow us to identify the radial regions in which deviations occur.

Table~\ref{tab:shell_cumulative_cosmography} reports the shell-averaged and the cumulative estimates of the cosmographic parameters in redshift intervals up to $z=1$, chosen according to the coverage of the velocity data and the deviations of $\Delta H_0$ from the background value.
Fig.~\ref{3} displays the results of Table~\ref{tab:shell_cumulative_cosmography}.
Both reconstructions yield deceleration parameters in reasonable agreement with the background value. Conversely, the jerk parameter strongly deviates from $j_0=1$ at $z<0.15$, for the shell-averaged estimates and at $z<0.2$, for the cumulative estimates. A second deviation from the background value emerges only in the B\'ezier reconstruction around $z\simeq0.3$ - $0.5$ in the shell-averaged estimates and at $z>0.3$ in the cumulative analysis.

\section{A possible dark sector conversion}
\label{sezione4}

The behavior of the reconstructed Hubble rate residuals raises the possibility that peculiar flows may coexist with a transient energy exchange within the dark sector.
We investigate this possibility without identifying a radial light cone profile with a homogeneous cosmological history.
In particular, we distinguish an apparent EoS inferred from $\Delta H_0(z)$ from the physical EoS of an interacting dark sector.
The former is a kinematic quantity, whereas the latter requires a dynamical description. 

\subsection{Reconstruction of the apparent EoS}
\label{sec:apparent_EoS}

Following Sec.~\ref{sec:obs}, we write the expansion rate as $H_{\rm eff}(z)=H_0 E(z)[1+d(z)]$, where $d(z)=\Delta H_0(z)/H_0$. If the observed residuals were attributed to a homogeneous expansion, assuming general relativity, spatial flatness and separately conserved pressureless matter with its reference normalization, the apparent DE density, $R_{\rm app}(z)\equiv\rho_{\rm DE}^{\rm app}(z)/\rho_{\rm ref}$, would be
\begin{equation}
 R_{\rm app}(z)
 =1-\Omega_{m0}+E^2(z)d(z)[2+d(z)],
\end{equation}
where we define $\rho_{\rm ref}=3M_{\rm Pl}^2H_0^2$ and $M_{\rm Pl}^{-2}=8\pi G$.

The associated pressure and EoS follow from the continuity equation,
\begin{subequations}
    \begin{align}
\frac{p_{\rm DE}^{\rm app}(z)}{\rho_{\rm ref}}&=-R_{\rm app}(z)+\frac{1+z}{3}R_{\rm app}'(z),\\
w_{\rm app}(z)&=-1+\frac{1+z}{3}\frac{R_{\rm app}'(z)}{R_{\rm app}(z)},
    \end{align}
\end{subequations}
where primes denote redshift derivatives.
For $R_{\rm app}>0$, a phantom crossing is characterized by $R_{\rm app}'=0$, namely
\begin{equation}
 2E^2(z)[1+d(z)]d'(z)+[E^2(z)]'d(z)[2+d(z)]=0,
\end{equation}
%
%
where, by virtue of Eqs.~\eqref{opH} and \eqref{bezier_density}\textbf{,} we have
\begin{align}
\label{crossing}
 d'(z)={}&-\frac{1}{3} [f(z)D(z)]'\delta_0^{(n)}\nonumber\\
 {}&-\frac{nf(z)D(z)}{3y_*(1+z)^2}\sum_{k=0}^{n-1}(b_{k+1}-b_k)B_{k,n-1}(z),
\end{align}
with the definitions $B_{k,n}(z)=\binom nk y(z)^k[1-y(z)]^{n-k}$ and $y_*=z_{\rm CMB}/(1+z_{\rm CMB})$.
The resulting apparent EoS is reported in Table~\ref{tab:phase-w} and shown in Fig.~\ref{phase-joint}.
The extrema of $\Delta H_0$ and the apparent crossings evaluated from Eq.~\eqref{crossing} generally occur at different redshifts, although they may lie close to each other.
The GP curve (see the top panel of Fig.~\ref{1}) exhibits the principal features near $z=\{0.050,\,0.150,\,0.539\}$, with additional crossings near $z=\{0.236,\,0.349\}$ and further structures above $z=0.6$.
The B\'ezier curve (see the top panel of Fig.~\ref{2}) gives crossings near $z=\{0.046,\,0.188,\,0.430\}$. In particular, the latter two delimit an apparent nonphantom interval, with phantom behavior in the adjacent redshift intervals.
Thus, the apparent phantom excursion around $z\sim0.1$ is common to both reconstructions, whereas the detailed crossing pattern depends on the adopted reconstruction.

The poles of the squared adiabatic sound speed
\begin{equation}
c_{a,\rm app}^2(z)=-\frac{2}{3}
+\frac{1+z}{3}\frac{R_{\rm app}''(z)}{R_{\rm app}'(z)},
\end{equation}
at the crossings arise because the apparent density derivative vanishes while the apparent pressure derivative does not, but do not imply divergent physical propagation speeds in a physical dark sector.

The apparent expansion exhibits a regime with $\dot H_{\rm eff}(z)>0$ near $z\sim0.1$ for both reconstructions.
In an exact flat FLRW realization with only dust and an interacting vacuum, this would require $\rho_m(z)=-2M_{\rm Pl}^2\dot H_{\rm eff}(z)$ leading to an inconsistency. 
{As discussed below, this behavior cannot be reproduced by the homogeneous interacting dark sector model with positive energy densities, motivating a distinction between the peculiar flow and homogeneous contributions.}

\subsection{Peculiar flows and dark sector transition}
\label{sec:peculiar_dark_sector}

In Sec.~\ref{sec:apparent_EoS}, we interpreted deviations from the background $\Lambda$CDM entirely in terms of peculiar flows
associated with matter inhomogeneities. However, the observed expansion history may also contain a contribution arising from a modification of the underlying homogeneous expansion.
This distinction becomes particularly relevant when deviations from the
background are interpreted in terms of an effective DE EoS that may exhibit phantom behavior.

To investigate this possibility, let $H_{\rm bg}(z)$ and $f_{\rm bg}(z)$ denote the homogeneous expansion rate and the matter growth rate in the presence of a possible
transition in the dark sector, respectively.
Within the adopted linear monopole and growing mode approximations, we write
\begin{equation}
H_{\rm obs}(z)\simeq H_{\rm bg}(z)
\left[1-\frac{f_{\rm bg}(z)}{3}
\delta_{\rm LC}(z)\right],
\label{joint_expansion}
\end{equation}
where $\delta_{\rm LC}(z)$ is the light cone density contrast.
With respect to the reference background, Eq.~\eqref{joint_expansion} gives
\begin{subequations}
\begin{align}
\Delta H_0^{\rm obs}(z)
&=\Delta H_0^{\rm tr}(z)
+\Delta H_0^{\rm pec}(z),\\
\Delta H_0^{\rm tr}(z)
&=\frac{H_{\rm bg}(z)}{E(z)}-H_0,\\
\Delta H_0^{\rm pec}(z)
&=-\frac{H_{\rm bg}(z)f_{\rm bg}(z)}
{3E(z)}\delta_{\rm LC}(z),
\end{align}
\label{joint_residual}
\end{subequations}
{where $\Delta H_0^{\rm obs}(z)$ denotes the total observed expansion residual, while $\Delta H_0^{\rm tr}(z)$ and $\Delta H_0^{\rm pec}(z)$ account for the homogeneous part and the effect of peculiar flows, respectively}.
This decomposition is phenomenological, not representing a complete relativistic treatment of light cone observables.
It retains the identification between the effective expansion departure and the previously considered local peculiar velocity divergence.

For a specified homogeneous background, the density contrast required to reproduce the observed residual is
\begin{equation}
\delta_{\rm LC}^{\rm req}(z)=
-\frac{3E(z)}{H_{\rm bg}(z)f_{\rm bg}(z)}
\left[
\Delta H_0^{\rm obs}(z)
-\Delta H_0^{\rm tr}(z)
\right].
\label{required_contrast}
\end{equation}
Thus, a homogeneous transition can account for part of the observed expansion residual, reducing or otherwise modifying the contribution required from peculiar flows.
The corresponding density and velocity profiles must remain consistent with the luminosity density and radial peculiar velocity measurements.
A combined interpretation would therefore require a new joint analysis. Simply adding a homogeneous transition to the peculiar flow reconstruction obtained under the reference $\Lambda$CDM background would double-count
part of the same expansion residual.

As an example of the homogeneous transition, we consider a dark sector composed of a vacuum-like reservoir $X$, with $p_X=-\rho_X$ and a relativistic component $Y$, with $p_Y=\rho_Y/3$.
We assume that energy can be transferred from $X$ to $Y$, adopting $Q>0$ for this direction of transfer.
The background evolution is governed by
\begin{subequations}
\begin{align}
&\dot\rho_X(z)=-Q(z),\\
&\dot\rho_Y(z)+4H_{\rm bg}(z)\rho_Y(z)=Q(z),\\
&\dot\rho_m(z)+3H_{\rm bg}(z)\rho_m(z)=0,\\
&\rho_m(z)+\rho_X(z)+\rho_Y(z)=3M_{\rm Pl}^2H_{\rm bg}^2(z).
\end{align}
\label{dark_conversion}
\end{subequations}
The interaction redistributes energy within the dark sector while preserving the conservation of its total energy-momentum tensor.
The vacuum-like reservoir loses energy, while the relativistic component receives energy and simultaneously dilutes through cosmological expansion.

{
An important consistency condition follows from the
Raychaudhuri equation for this homogeneous model,
\begin{equation}
-2M_{\rm Pl}^2\dot H_{\rm bg}
=\rho_m+\frac{4}{3}\rho_Y\geq0,
\label{raychaudhuri_dark}
\end{equation}
where we assumed positive matter and dark radiation densities. Therefore, the homogeneous expansion cannot exhibit $\dot H_{\rm bg}\geq0$, irrespective of
the energy transfer rate $Q$.
The apparent $\dot H_{\rm eff}\geq0$ must consequently be distinguished from the evolution of the physical homogeneous
background. Within the present interpretation,
peculiar flows may contribute to this difference.
}

The effective EoS obtained by formally
treating the reservoir as separately conserved and the physical EoS of the combined dark sector are, respectively,
\begin{subequations}
\begin{align}
w_X^{\rm eff}(z)&=-1+\frac{Q(z)}{3H_{\rm bg}(z)\rho_X(z)},\\
w_{\rm DE}^{\rm phys}(z)
&=-1+\frac{4\rho_Y(z)}{3[\rho_X(z)+\rho_Y(z)]},
\label{phase-w-phys}
\end{align}
\end{subequations}
where $w_X^{\rm eff}(z)$ must be distinguished from the intrinsic EoS of the reservoir, which remains $w_X=-1$.

For positive densities and $Q\geq0$, both $w_X^{\rm eff}$ and $w_{\rm DE}^{\rm phys}$ are nonphantom.
In particular, the physical EoS of the combined dark sector cannot cross $w=-1$ in this minimal model.
Nevertheless, this does not exclude apparent phantom behavior inferred from the observed expansion.
To illustrate this distinction, we define the normalized densities of the homogeneous and apparent dark sectors
\begin{subequations}
\begin{align}
R_{\rm bg}(z)
&=\frac{H_{\rm bg}^2(z)}{H_0^2}
-\Omega_{m0}(1+z)^3,\\
R_{\rm app}(z)
&=\frac{H_{\rm obs}^2(z)}{H_0^2}
-\Omega_{m0}(1+z)^3.
\end{align}
\label{phase_density}
\end{subequations}
Expanding Eq.~\eqref{joint_expansion} to first order in $\delta_{\rm LC}(z)$ gives
\begin{equation}
R_{\rm app}(z)\simeq R_{\rm bg}(z)
-\frac{2H_{\rm bg}^2(z)}{3H_0^2}
f_{\rm bg}(z)\delta_{\rm LC}(z).
\label{apparent_density_correction}
\end{equation}
Therefore, an oscillatory contribution from peculiar flows can modify the apparent dark sector density, even if the underlying homogeneous density evolves smoothly.

If the entire observed expansion is interpreted as homogeneous, the corresponding apparent EoS is
\begin{equation}
w_{\rm DE}^{\rm app}(z)
=-1+\frac{1+z}{3}
\frac{R_{\rm app}'(z)}{R_{\rm app}(z)}.
\label{apparent_w}
\end{equation}
For positive $R_{\rm app}(z)$, intervals with
$R_{\rm app}'(z)<0$ correspond to apparent phantom regimes. Such intervals need not imply that the physical dark sector has $w_{\rm DE}^{\rm phys}(z)<-1$, since the reconstructed $R_{\rm app}(z)$ also contains
the peculiar flow contribution.

Conversely, if the homogeneous component can be isolated, its physical interpretation can be tested through an inverse reconstruction. Defining $R(z)=R_{\rm bg}(z)=[\rho_X(z)+\rho_Y(z)]/\rho_{\rm ref}$,
the conservation equations yield
\begin{subequations}
\begin{align}
\frac{\rho_Y(z)}{\rho_{\rm ref}}
&=\frac{(1+z)}{4}R'(z),\\
\frac{\rho_X(z)}{\rho_{\rm ref}}
&=R(z)-\frac{1+z}{4}R'(z),\\
\frac{Q(z)}{H_{\rm bg}(z)\rho_{\rm ref}}
&=\frac{(1+z)}{4}
\left[3R'(z)-(1+z)R''(z)\right].
\end{align}
\label{inverse_conversion}
\end{subequations}
A physical conversion from vacuum energy into a relativistic component requires the homogeneous dark sector to satisfy the following conditions:
\begin{subequations}
\begin{align}
&3R'\geq(1+z)R''(z),\\
&R'(z)\geq0,\\ 
&4R(z)\geq(1+z)R'(z).
\label{conversion_conditions}
\end{align}
\end{subequations}
In particular, applying
Eq.~\eqref{inverse_conversion} directly to an oscillatory $R_{\rm app}(z)$ can formally produce negative component densities or negative energy transfer rates.
At any local minimum with $R_{\rm app}'(z)=0$ and $R_{\rm app}''(z)>0$, the inferred transfer rate is negative. This demonstrates that the complete apparent oscillation cannot be interpreted as a single episode of positive energy release within this minimal model.

Accordingly, a physically admissible homogeneous transition may contribute to the smooth component of the expansion history, while peculiar flows generate part of its apparent oscillatory behavior. 
Establishing such a separation requires a simultaneous reconstruction of the background evolution and the peculiar flow field, since the two contributions cannot be inferred uniquely from expansion measurements alone.

\subsection{Finite duration conversion and its EoS}

The apparent B\'ezier crossings motivate, but do not determine, a candidate interval for an episode of energy release, with endpoints $z_{\rm in}=0.429$ and $z_{\rm out}=0.188$, ordered in cosmic time. Let $u=(z-z_{\rm out})/(z_{\rm in}-z_{\rm out})$ and introduce a converted fraction
\begin{equation}
 \chi(z)=\begin{cases}
 0,&z\geq z_{\rm in},\\
 1-10u^3+15u^4-6u^5,&z_{\rm out}<z<z_{\rm in},\\
 1,&z\leq z_{\rm out},
 \end{cases}
\end{equation}
with smooth first and second derivatives at the endpoints.
Imposing $Q(z)=\ell\dot\chi(z)$, $\ell>0$ and $\dot z=-(1+z) H_{\rm bg}(z)$, we find within the conversion interval
\begin{equation}
 \frac{Q(z)}{H_{\rm bg}(z)\rho_{\rm ref}}=\frac{30\lambda(1+z)}{z_{\rm in}-z_{\rm out}}u^2(1-u)^2,
\end{equation}
where $\lambda=\ell/\rho_{\rm ref}$. The source vanishes outside this interval. With initial conditions $\rho_X(z)=(1-\Omega_{m0})\rho_{\rm ref}$ and $\rho_Y(z)=0$ before conversion, the exact background solution is
\begin{subequations}
\begin{align}
 \frac{\rho_X(z)}{\rho_{\rm ref}}&=1-\Omega_{m0}-\lambda\chi(z),\\
 \frac{\rho_Y(z)}{\rho_{\rm ref}}&=\lambda I(z),
\end{align}
\end{subequations}
where
\begin{equation}
I(z)=
\begin{cases}
\displaystyle (1+z)^4\int_z^{z_{\rm in}}\frac{-\chi'(v)}{(1+v)^4}\,dv,\quad &z<z_{\rm in},\\
0,\quad &z\geq z_{\rm in}.
\end{cases}
\end{equation}

Thus, the physical and the effective EoSs are
\begin{subequations}
\label{explicit-w-phase}
\begin{align}
w_{\rm DE}^{\rm phys}(z)&=-1+\frac{4\lambda I(z)}{3[1-\Omega_{m0}-\lambda\chi(z)+\lambda I(z)]},\\
w_X^{\rm eff}(z)&=-1-\frac{\lambda(1+z)\chi'(z)}{3[1-\Omega_{m0}-\lambda\chi(z)]}.
\end{align}
\end{subequations}
Inserting Eqs.~\eqref{explicit-w-phase} into the Friedmann equation gives
\begin{equation}
 \frac{H_{\rm bg}^2(z)}{H_0^2}=\Omega_{m0}(1+z)^3+(1-\Omega_{m0})-\lambda\chi(z)+\lambda I(z).
\end{equation}
The radiation produced during conversion continues to dilute as $(1+z)^4$ afterwards. Accordingly, $w_X^{\rm eff}$ returns to $-1$ at the end of conversion, whereas $w_{\rm DE}^{\rm phys}$ approaches $-1$ only as the remaining radiation dilutes. The combined sector has $c_{a,\rm DE}^2=1/3-Q/(3H_{\rm bg}\rho_Y)$ whenever $\rho_Y>0$. This quantity is again a background derivative, so that the interaction and its perturbations must be specified to guarantee stability.

The apparent density decreases from $\simeq0.817\rho_{\rm ref}$ to $\simeq0.643\rho_{\rm ref}$ across $(z_{\rm out},z_{\rm in})$, giving $\Delta R_{\rm app}\simeq0.1744$. We define an possible fractional contribution $\eta$ by requiring the net homogeneous density decrease during the interval to equal $\eta\Delta R_{\rm app}$. This fixes
\begin{equation}
 \lambda=\frac{\eta\Delta R_{\rm app}}{1-I(z_{\rm out})},
\end{equation}
where $I(z_{\rm out})\simeq0.688$, accounts for the radiation still present at the end of conversion. 

\begin{figure}
\centering
{\hspace{-0.5cm}
\includegraphics[width=1.04\linewidth]{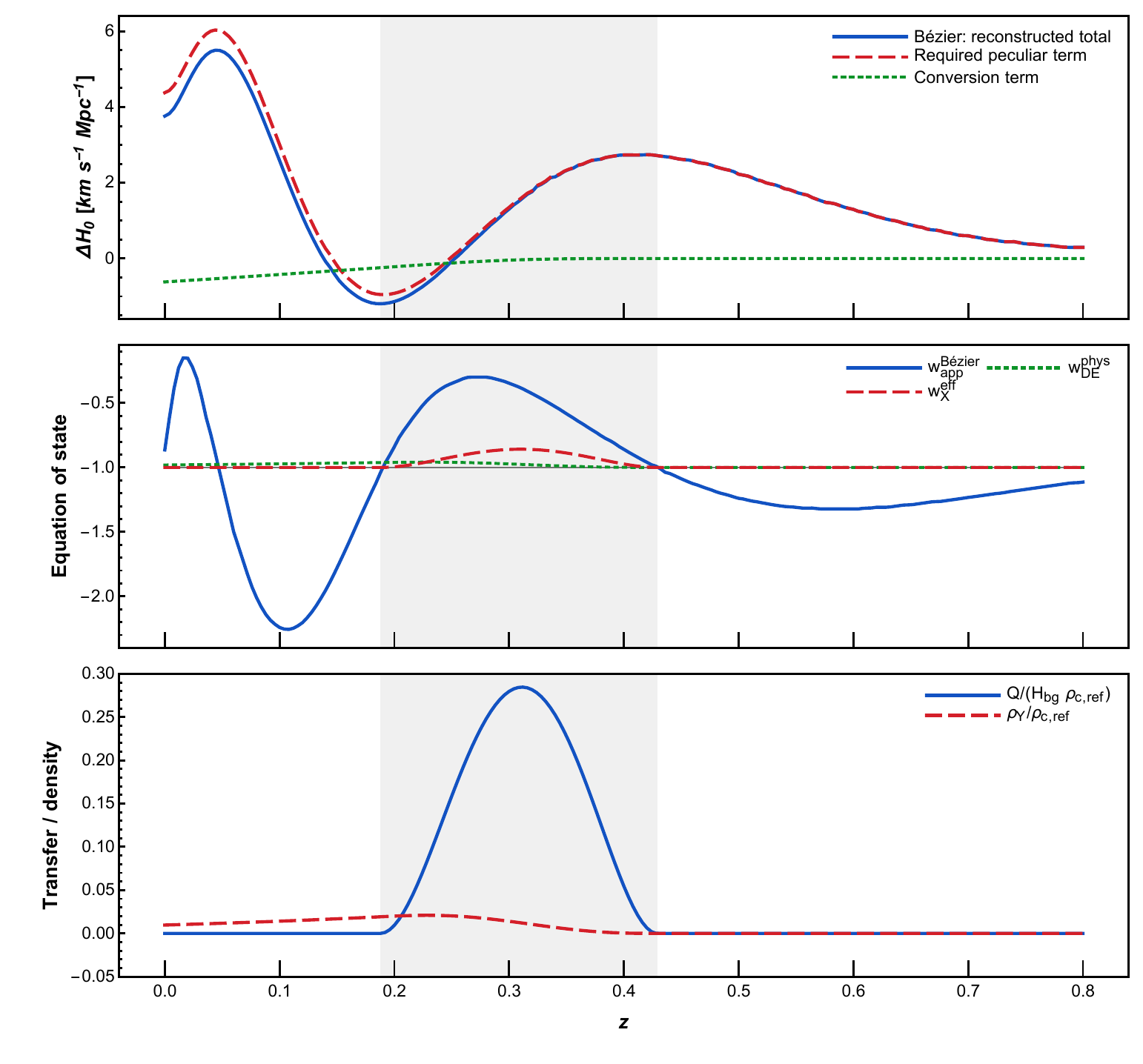}}
\vspace{-0.8cm}
\caption{Joint B\'ezier reconstruction for $\eta=0.05$. Top: decomposition of the expansion rate residuals. Middle: apparent, physical and effective EoSs of the conversion model. Bottom: energy transfer rate and accumulated dark radiation. The shaded interval is bounded by the selected B\'ezier crossings.}
\label{phase-joint}
\end{figure}

Referring to Fig.~\ref{phase-joint}, for the benchmark $\eta=0.05$, we obtain $\lambda\simeq0.0279$, $\max[Q/(H_{\rm bg}\rho_{\rm ref})]\simeq0.285$ at $z\simeq0.311$ and $\max(w_{\rm DE}^{\rm phys})\simeq-0.959$ at $z\simeq0.228$. The effective vacuum EoS reaches approximately $-0.859$ during conversion and equals $-1$ elsewhere. The present combined dark sector EoS is $w_{\rm DE}^{\rm phys}(0)\simeq-0.981$. Table~\ref{tab:phase-w} reports the corresponding values at different redshifts.
\begin{table}
\centering
\caption{Apparent EoS inferred from the GP and B\'ezier reconstructions, compared with the physical dark sector EoS and the effective vacuum EoS.}
\label{tab:phase-w}
\setlength{\tabcolsep}{12.pt}
\renewcommand{\arraystretch}{1.}
\scriptsize
\begin{tabular}{ccccc}
\toprule
$z$ & $w_{\rm app}^{\rm B\acute ezier}$ & $w_{\rm app}^{\rm GP}$ & $w_{\rm DE}^{\rm phys}$ & $w_X^{\rm eff}$\\
\midrule
0.05 & $-1.14$ & $-1.01$ & $-0.977$ & $-1.000$\\
0.10 & $-2.22$ & $-2.59$ & $-0.972$ & $-1.000$\\
0.15 & $-1.74$ & $-1.01$ & $-0.967$ & $-1.000$\\
0.19 & $-0.97$ & $-0.67$ & $-0.962$ & $-1.000$\\
0.25 & $-0.33$ & $-1.06$ & $-0.960$ & $-0.920$\\
0.30 & $-0.34$ & $-1.08$ & $-0.973$ & $-0.861$\\
0.40 & $-0.86$ & $-0.72$ & $-0.999$ & $-0.973$\\
0.50 & $-1.23$ & $-0.55$ & $-1.000$ & $-1.000$\\
0.60 & $-1.30$ & $-1.17$ & $-1.000$ & $-1.000$\\
0.80 & $-1.09$ & $-1.62$ & $-1.000$ & $-1.000$\\
\bottomrule
\end{tabular}
\end{table}

The shifts in the density contrast reported in Table~\ref{tab:phase-bench} are obtained by adopting the approximate growth prescription for a smooth dark sector, $f_{\rm bg}(z)\simeq\Omega_m(z)^\gamma$, together with its reference counterpart. Recomputing both radial velocity profiles with the corresponding comoving distances and the same numerical quadrature, we find maximum shifts below $z=0.6$ of approximately $54$, $273$ and $552\,\mathrm{km\,s^{-1}}$, respectively. These estimates quantify the changes in the velocity field to be tested against observations, without establishing their statistical compatibility with the data. 
The growth-index prescription neglects the perturbations of the interacting sectors and must be replaced by a self-consistent perturbative calculation in a definitive analysis.

\begin{table}
\centering
\caption{Conversion amplitudes with the redshift endpoints fixed to the selected B\'ezier crossings. The last column is the homogeneous contribution to the present expansion residual.}
\label{tab:phase-bench}
\setlength{\tabcolsep}{7.pt}
\renewcommand{\arraystretch}{1.}
\scriptsize
\begin{tabular}{ccccc}
\toprule
$\eta$ & $\lambda$ & $\max(w_{\rm DE}^{\rm phys})$ & $\max|\Delta\delta_{\rm LC}|$ & $\Delta H_0^{\rm tr}(0)$\\
&&&& $[\mathrm{km\,s^{-1}\,Mpc^{-1}}]$\\
\midrule
0.01 & 0.0056 & $-0.992$ & 0.010 & $-0.12$\\
0.05 & 0.0279 & $-0.959$ & 0.052 & $-0.62$\\
0.10 & 0.0559 & $-0.917$ & 0.104 & $-1.24$\\
\bottomrule
\end{tabular}
\end{table}

Since $\dot\rho_X+\dot\rho_Y=-4H_{\rm bg}\rho_Y$, the homogeneous dark sector density is nonincreasing in cosmic time. For the adopted preconversion normalization, the conversion lowers the present homogeneous Hubble rate and, thus, does not alleviate the Hubble tension.

\subsection{Thermal response through latent heat}

The two apparent EoS crossings define a candidate interval for energy conversion, but do not establish the occurrence of a thermodynamic phase transition. 
In particular, a metastable phase would require a free energy scenario with distinct minima separated by a potential barrier, together with a microscopic mechanism governing the conversion.
Neither the reconstructed $w_{\rm app}$ nor the imposed $\chi$ establishes the existence of such a barrier.

{To clarify the thermodynamic interpretation, we consider two hypothetical equilibrium phases $A$ and $B$ at a critical
temperature $T_c$. 
Assuming equal pressures $p$ and negligible chemical potentials $\mu$ in the Euler equilibrium relation $Ts=\rho+p-\mu n$ provides the latent heat density released in the transition
\begin{equation}
\ell_{\rm lat}
=T_c(s_A-s_B)=\rho_A-\rho_B,
\end{equation}
where $\rho$ and $s$ denote energy and entropy densities and $n$ labels the particle number density.
From the above, one would identify $s=(\rho+p)/T$, albeit it is not physically valid, because using the apparent pressure during the phantom regime would give a negative apparent entropy.}

{The energy release parameter $\ell$ entering $Q=\ell\dot\chi$ in the background model can be identified with $\ell_{\rm lat}$ only after
specifying the microscopic phases and their energy budget.
In our model, $X$ and $Y$ describe an energy reservoir\footnote{The reservoir model provides an effective description of the energy available for conversion without specifying the underlying free energy at finite temperature.} and a relativistic receiving component, respectively, and are directly identified with the phases $A$ and $B$.}

{Nevertheless, the entropy evolution of the receiving component can be characterized under additional assumptions.
If $Y$ thermalizes with negligible $\mu$, the Gibbs relation in a comoving volume $V=V_0a^3$ gives
\begin{equation}
T_Y\dot S_Y=VQ\geq0.
\end{equation}
For $\rho_Y=\alpha_Y T_Y^4$, with constant $\alpha_Y>0$,
the entropy and constant volume heat capacity densities are, respectively
\begin{subequations}
\begin{align}
&s_Y=\frac{4}{3}\alpha_Y T_Y^3,\\
&c_{V,Y}=4\alpha_Y T_Y^3.
\end{align}
\end{subequations}
These expressions describe a thermalized relativistic component, but do not determine the entropy balance of the converting reservoir or establish the thermodynamic
nature of the transition. 
For pure heat exchange between two sectors in equilibrium, the total entropy production is $VQ(1/T_Y-1/T_X)$ and a complete conversion model must also account for changes in phase composition and any chemical affinities.}

{The physical constant volume heat capacity density of a two-phase mixture, neglecting interfaces, has the schematic form
\begin{equation}
 c_V=(1-\chi)c_{V,A}+\chi c_{V,B}+(\rho_B-\rho_A)\left(\frac{\partial\chi}{\partial T}\right)_{V,N}.
\end{equation}
At coexistence the last term is $-\ell_{\rm lat}(\partial\chi/\partial T)_{V,N}$. A rapid phase conversion upon cooling can therefore enhance the heat capacity. 
However, the prescribed $\chi(z)$ specifies a cosmological trajectory, not the partial derivative at fixed volume and particle number. Neither the temperature dependence of the free energies nor the physical heat capacity is determined by the expansion reconstruction.}

For comparison, a formal thermal response can be assigned to the apparent reconstructed dark sector by imposing $T=T_0(1+z)^\beta$, with $\beta\ne0$ and identifying its apparent enthalpy with the equilibrium expression, $Ts$.
This yields, {defining $C_{\rm path}\equiv T\,dS_{\rm app}/dT$},
\begin{subequations}
\begin{align}
S_{\rm app}
&=\frac{V_0\rho_{\rm ref}}
{3T(1+z)^2}R_{\rm app}'(z),\\
C_{\rm path}
&=\frac{V_0\rho_{\rm ref}}
{3\beta T(1+z)}
\left[
R_{\rm app}''(z)
-\frac{\beta+2}{1+z}R_{\rm app}'(z)
\right].
\end{align}
\end{subequations}
At a simple phantom crossing, {where $R_{\rm app}'=0$,} this response remains finite and is proportional to $R_{\rm app}''$. For $\beta>0$, density minima and maxima therefore correspond to opposite signs of $C_{\rm path}$.
However, $S_{\rm app}$ and $C_{\rm path}$ are formal quantities {related to the curvature of the apparent density at the crossings.
They cannot be identified with physical entropy or specific heat \cite{Luongo2014SpecificHeat,
Capozziello2022ThermodynamicDE}. 
Consequently, the apparent EoS crossings do not establish a metastable state, latent heat release, or a thermodynamic phase transition \cite{Luongo2026BubbleNucleation}.}

A further extension can incorporate a bulk dissipative stress $\Pi$ in a material component. For an energy source $J$ entering that component, its continuity and entropy equations read
\begin{subequations}
    \begin{align}
 &\dot\rho+3H(\rho+p+\Pi)=J,\\
 &T\dot S=V[J-3H\Pi-\mu(\dot n+3Hn)].
    \end{align}
\end{subequations}
{Employing a truncated relaxation law $\tau_\Pi\dot\Pi+\Pi=-3\zeta H$ and assuming   a short bulk viscous relaxation time $\tau_\Pi>0$ and a constant bulk viscosity coefficient $\zeta\geq0$,
yields,}
\begin{subequations}
    \begin{align}
 \Pi&\simeq-3\zeta H+3\zeta\tau_\Pi\dot H,\\
 \dot\rho+3H(\rho+p)&\simeq J+9\zeta H^2-9\zeta\tau_\Pi H\dot H.
    \end{align}
\end{subequations}
Thus, a correction involving $\dot H$ can arise from dissipative relaxation. The full causal entropy current, transport coefficients and perturbative dispersion relation must be specified before inferring stability or positive entropy production beyond the instantaneous limit. 
To isolate the effects of the energy conversion, we neglect this additional stress in our numerical benchmark. 
Specific heat is a response function, not an independent energy source in the Friedmann equation.


\subsection{Discussion and limitations}\label{sezione5}

The joint reconstructions provide a viable description of the three observables in terms of a common density field within linear perturbation theory. Nevertheless, our results depend on several assumptions.
\begin{itemize}
\item[-] We adopt a radial monopole, whereas large-scale peculiar flows generally exhibit angular structure.
\item[-] Linear perturbation theory may become inaccurate for sufficiently large reconstructed contrasts.
\item[-] The $\Lambda$CDM background is assumed when converting redshifts into comoving radii.
\item[-] CF4 data are rescaled according to the reference value of $H_0$.
\item[-] Luminosity density is a biased tracer whose normalization, evolution, selection function and sky coverage affect the inferred density contrast.
\item[-] The binned cosmographic parameters do not account for light propagation effects, anisotropic expansion and relativistic corrections beyond the adopted linear peculiar velocity description.
\item[-] Accounting for spatial averaging and backreaction would require knowledge of the expansion variance and shear, together with a suitable definition of the averaging domain and hypersurface.
\end{itemize}
These limitations cannot be addressed solely through the proposed global reconstructions.
Accordingly, this work focuses on testing the observational consistency of an interpretation of the expansion residuals in terms of peculiar flows and does not claim an effective DE EoS.

\section{Outlooks and perspectives}\label{sezione6}

In this work, we investigated whether the departures from the expansion history inferred from CMB observations can be  interpreted in terms of peculiar motions sourced by matter inhomogeneities. Our purpose was to examine to what extent the Hubble tension and the redshift dependence of the inferred expansion rate can be associated with the matter distribution in the nearby Universe, without modifying the underlying cosmological background at the outset.

To this end, we developed an inverse reconstruction procedure based on the relations between the expansion rate residuals, the radial peculiar velocities and the matter density contrast in linear perturbation theory. We considered two complementary approaches, namely a joint GP reconstruction and a global B\'ezier interpolation. In both cases, the three observational quantities were reconstructed from a common radial density field, whose evolution was determined by the growth of matter perturbations in the reference cosmological model. From the same field, we also inferred the gravitational potential along the past light cone.
Both reconstructions exhibited a narrow peak in the expansion rate residual at $z\simeq0.1$ and a broader departure at intermediate redshifts. The latter was more pronounced in the B\'ezier reconstruction, peaking at $z\simeq0.4$. The corresponding density and velocity profiles suggested that departures from the reference expansion history can be associated with successive regions of underdensity and the peculiar motions sourced by them. However, the detailed structure of these departures depended on the reconstruction procedure. The inferred gravitational potential remained within the weak-field regime, although its amplitude was relatively large.

We further investigated the cosmographic consequences of the reconstructed peculiar velocity field. In particular, we derived the corrections to the local deceleration and jerk parameters and evaluated their averages over spherical shells and cumulative volumes. We found that the deceleration parameter remained close to its homogeneous counterpart, whereas the jerk exhibited  greater sensitivity to the radial velocity divergence, in agreement with previous results, see e.g. Refs.  \cite{MukherjeeSen2025Anomalies,GuptaChoudhury:2026gsl}. Both reconstructions yielded a present epoch jerk of $\simeq 0.72$ at $z\leq0.1$, compared with unity in the standard $\Lambda$CDM. Accordingly, departures from the standard cosmographic predictions may arise from the local matter distribution even when the underlying homogeneous expansion is preserved.

Afterwards, we examined the consequences of attributing the reconstructed expansion residuals entirely to a homogeneous DE component. Under this interpretation, both reconstruction procedures yielded an apparent phantom regime at $z\simeq0.1$, followed by further crossings of the phantom divide whose positions depended on the adopted reconstruction. We also found that the formal squared adiabatic sound speed diverged at the crossings. Such divergences followed from the vanishing derivative of the apparent DE density and did not necessarily correspond to physical instabilities. These results suggested that the EoS inferred from the observed expansion may differ considerably from the physical EoS of DE when peculiar motions are neglected.

Motivated by the reconstructed crossings, we explored the possibility that peculiar motions coexist with a finite episode of energy conversion within the dark sector. We considered a vacuum component transferring energy to a relativistic fluid and distinguished the homogeneous contribution to the expansion residual from that induced by peculiar motions. Within this description, the physical DE EoS remained nonphantom despite the occurrence of apparent phantom regimes in the reconstructed expansion history. However, we found that the entire oscillatory behavior could not be reproduced by a single episode of positive energy release. Further, for the adopted initial normalization, the conversion reduced the present homogeneous expansion rate, requiring a larger peculiar contribution to reproduce the local determination of the Hubble constant. Consequently, the proposed energy conversion did not independently alleviate the Hubble tension.

We finally discussed the thermodynamic interpretation of this process in terms of latent heat, entropy production and specific heat. We showed that positive energy transfer into relativistic component at equilibrium produces entropy in the receiving sector. A complete thermodynamic description of the conversion, however, requires knowledge of the free energies and temperatures of the two phases and the microscopic mechanism driving the energy release. In particular, the reconstructed crossings cannot establish the existence of a phase transition, while the thermal response inferred along the cosmological trajectory cannot be identified with the equilibrium heat capacity. We also discussed how dissipative relaxation could introduce corrections involving the time derivative of the Hubble rate into the energy balance of the dark sector.

Overall, our results offer a phenomenological test of whether peculiar motions drive part of the observed departures from the standard expansion history. The agreement between the two reconstructions on several features motivates further investigation of this interpretation. Nevertheless, the assumptions of spherical symmetry, linear growth and a fixed background distance-redshift relation, together with the uncertainties associated with the calibration of peculiar velocities and the use of luminosity density as a tracer of matter, prevent us from drawing a definitive conclusion on the origin of the Hubble tension.

Future developments will concern a relativistic treatment of light propagation through the reconstructed matter distribution, the inclusion of angular multipoles in the peculiar velocity field and a possible perturbative description of the interacting dark sector. These developments will enable us to understand whether the observed departures from homogeneous expansion can be accounted for by matter inhomogeneities alone or whether an additional contribution associated with the dynamics of DE is required.
{From an observational perspective, future investigations will aim to verify the double peak structure in the
expansion rate residuals using additional datasets, such as the Type Ia supernova compilations Pantheon+ \citep{Scolnic:2021amr} and DES-SN5YR \citep{DES:2024hip}, or by replacing DESI-BAO measurements with those from SDSS (BOSS/eBOSS) \citep{eBOSS:2020yzd}.} Particular attention will be devoted to extract high-redshift cosmography \cite{Capozziello2018Chebyshev,
Capozziello2020Cosmography} from our treatment to check its goodness in view of the most recent data and outcomes about DE evolution \cite{Luongo2024DESICosmography,
Alfano2026PeculiarCosmography,Carloni2025DESIDarkEnergy,
Luongo2025DEReconstruction,Muccino2026DarkEnergy,Luongo2025CosmicDipole}.

\section*{Acknowledgments}
The authors acknowledge the Brera and Catania National Institutes for Astrophysics. The authors are also very grateful to Amjan Ananda Sen for debates and discussions on dark energy evolution during his stay at the University of Camerino. OL is thankful to 
the Istituto Nazionale di Fisica Nucleare (INFN), Iniziativa Specifica QGSKY.

\bibliographystyle{apsrev4-2}
\bibliography{biblio}

\appendix

\newpage

\section{Background-rescaled CF4 data}
\label{app:Hi}

The CF4 radial-flow reconstruction is inferred from
departures of the observed redshift-distance relation
from the background Hubble expansion. At lowest order,
\begin{equation}
cz \simeq H_0 d + v_r,
\label{cz-H0d-vr}
\end{equation}
implying a dependence on the
adopted value of $H_0$ \cite{Duangchan:2025uzj}.

For a meaningful comparison, the CF4 data must be expressed in the background value of $H_0$ adopted throughout the present analysis. Rather than applying a direct kinematic correction based on
Eq.~\eqref{cz-H0d-vr}, we determine this dependence
empirically from the CF4 reconstructions, which were
obtained through MCMC analyses
\cite{Duangchan:2025uzj}.

Let $d_h \equiv h\,d$ denote the distance used in the CF4 analysis, where $h=H_0/(100\,{\rm km\,s^{-1}\,Mpc^{-1}})$.
At each fixed $d_h$, we consider the $N=6$ radial flow
profiles reconstructed for $H_{0,i}=\{74.6,75.0,75.4,75.8,76.2,76.6\}$~km~s$^{-1}$~Mpc$^{-1}$.
The dependence of the reconstructed radial flow
on $H_{0,i}$ is approximated by a linear regression,
\begin{equation}
V_r(d_h;H_{0,i}) =
A(d_h)+K(d_h)(H_{0,i}-H_{0,1})+R_i(d_h),
\label{CF4-H0-linear}
\end{equation}
where $A(d_h)$ and $K(d_h)$ are the fitted intercept
and slope, respectively, while $R_i(d_h)$ denotes the residual associated with the $i$-th CF4 reconstruction. 
The coefficients are determined independently at each $d_h$ by minimizing the sum of squared residuals over the six profiles.

The radial flow profile corresponding to our reference background cosmology is then estimated by extrapolating the fitted linear component to $H_0$,
\begin{equation}
V_r^{\rm ext}(d_h;H_0) =
A(d_h)+K(d_h)(H_0-H_{0,1})\,.
\label{CF4-vr-background}
\end{equation}
This procedure retains the distance dependence of the response to $H_0$ inferred from the CF4 reconstructions.

To compare the observational pairs $\{z_k,V_{r,k}\}$ with our reconstructed $v_r(z)$, the CF4 distance coordinate is converted into redshift using the same reference background cosmology, $d_h = h\,r(z)$, where $r(z)$ is the comoving radial distance expressed in Mpc and the numerical value of $d_h$ is expressed in ${\rm Mpc}/h$.

The uncertainties associated with this procedure have two distinct contributions. The first is the uncertainty of the original CF4 reconstruction, $\sigma_{V_{r,\rm CF4}}(d_h)$. The second concerns the empirical dependence of the reconstructed radial flow on the assumed value of $H_0$.
The six CF4 profiles allow us to guarantee the accuracy of the linear approximation in the interval $74.6\leq H_0/({\rm km\,s^{-1}\,Mpc^{-1}})\leq76.6$. However, the reference value adopted here lies outside this interval and the validity of the linear dependence over the extrapolated range is not guaranteed.
We quantify departures from linearity through the residual dispersion,
\begin{equation}
s_R(d_h)=
\left[
\frac{1}{N-2}
\sum_{i=1}^{N}R_i^2(d_h)
\right]^{1/2},
\label{CF4-linear-dispersion}
\end{equation}
that accounts for the two fitted regression parameters.

The quantity $s_R(d_h)$ measures the scatter around the best-fitting linear relation within the sampled $H_{0,i}$. 
As a phenomenological prescription, we include this scatter in quadrature with the original CF4 uncertainty,
\begin{equation}
\sigma_{V_r}(d_h)=
\sqrt{\sigma_{V_{r,\rm CF4}}^2(d_h)+s_R^2(d_h)}\,.
\label{CF4-total-error}
\end{equation}
This prescription, however, neither considers possible systematic deviations from linearity outside the range covered by the CF4 reconstructions, nor takes into account that radial flow estimates are correlated.
Consequently, the uncertainties in
Eq.~\eqref{CF4-total-error} are not independent uncertainties. Thus, their use in a diagonal likelihood constitutes a working approximation, whose limitations must be taken into account when interpreting the joint GP reconstruction.

\section{Posterior of the linear-operator GP}
\label{app:posterior}

Let $\bm k_*(r)$ denote the vector of covariances
between a latent prediction $\delta_0(r)$ and
all latent nodes entering the observation operators.
The cross-covariance with the data is
$\bm c_*(r)=\mathcal A\bm k_*(r)$.

For a zero-mean GP prior, the posterior mean and
variance of the latent density field are
\begin{align}
\mu_\delta(r)
&=\bm c_*^{\rm T}(r)C^{-1}\bm y,
\label{postmean}\\
\sigma_\delta^2(r)
&=k(r,r)-\bm c_*^{\rm T}(r)
C^{-1}\bm c_*(r).
\label{postvar}
\end{align}
The posterior covariance between two arbitrary
radii is similarly given by
\begin{equation}
k_{\rm post}(r,r')
=k(r,r')-\bm c_*^{\rm T}(r)
C^{-1}\bm c_*(r').
\label{postcov}
\end{equation}
The reconstructed observables are obtained by
applying their linear operators $\mathcal L_X$ to the posterior density field. In particular, $\mu_X(z)=
\mathcal L_X[\mu_\delta]$ $
X\in\{\Delta H_0,v_r,\delta_K\}$, while their posterior covariance follows from
\begin{equation}
K_X(z,z')=
\mathcal L_X^{(z)}
\mathcal L_X^{(z')}
[k_{\rm post}].
\label{postobservablecov}
\end{equation}

The $1\sigma$ ($68\%$) and $2\sigma$ ($95\%$) credible bands are constructed from the posterior mean and standard deviation, assuming Gaussian conditional distributions.
These uncertainties are conditional on the optimized GP hyperparameters and the adopted background cosmology.

\section{Binning of CC data}
\label{app:cc_binning}

For graphical representation, the CC measurements in Figs.~\ref{1} and \ref{2} are binned into groups containing approximately five points each. 
This procedure yields seven bins, six containing five measurements and one containing four.

Within each bin $\Delta z_j$, the mean redshift, the expansion rate residual and the associated uncertainties, assuming statistically independent errors, are computed as
\begin{subequations}
\begin{align}
\bar z_j &= \sigma^2_{\overline{\Delta H}_{0,j}}
\displaystyle\sum_{i\in \Delta z_j} \frac{z_i}{\sigma_i^2},\\ 
\overline{\Delta H}_{0,j} &=
\sigma^2_{\overline{\Delta H}_{0,j}}\displaystyle\sum_{i\in \Delta z_j} \frac{\Delta H_{0,i}}{\sigma_i^2},\\ 
\sigma^{-2}_{\overline{\Delta H}_{0,j}} &=
\displaystyle\sum_{i\in \Delta z_j} \frac{1}{\sigma_i^2}\,,
\end{align}
\end{subequations}
where $\sigma_i$ denotes the uncertainty associated with the individual CC measurement.

\section{Selection of the B\'ezier degree}
\label{app:degree}

%
\begin{table*}
\centering
\caption{Global B\'ezier degree selection. The columns report: the degree $n$, the model, the mean cross validation scores (hereafter referred as CV), fold-based SE, the regularization coefficients, the $\chi^2$ evaluated at the penalized solution, the ${\rm eDoF}$ and AICc and BIC scores. Boldface identifies the smallest cross validation, AICc and BIC values.}
\label{tab:bezier_degree_selection}
\begingroup
\scriptsize
\setlength{\tabcolsep}{13.pt}
\renewcommand{\arraystretch}{.9}
\begin{tabular}{@{}clrrrrrrrr@{}}
\toprule
$n$ & Model & $\overline S_{\rm CV}$ & SE & $\lambda_{\rm c}$ & $\lambda_{\rm v}$ & $\chi^2_{\rm tot}$ & ${\rm eDoF}$ & AICc & BIC \\
\midrule
4 & Curv & 3.4809 & 0.7432 & $8.74\times 10^{-2}$ & $0$ & 184.69 & 1.92 & 188.85 & 193.38 \\
 & Curv+Vol & 3.4778 & 0.7506 & $8.74\times10^{-2}$ & $3.87\times10^2$ & 184.88 & 1.85 & 189.04 & 193.57 \\
5 & Curv & 3.2734 & 0.5705 & $4.92\times10^{-1}$ & $0$ & 164.33 & 2.56 & 170.66 & 177.36 \\
 & Curv+Vol & 3.2284 & 0.5809 & $0$ & $3.03\times10^{4}$ & 168.99 & 1.47 & 175.32 & 182.02 \\
6 & Curv & 3.3090 & 0.3952 & $3.38\times10^{-1}$ & $0$ & 156.21 & 3.13 & 164.76 & 173.58 \\
 & Curv+Vol & 3.0701 & 0.3358 & $0$ & $2.48\times10^{6}$ & 159.19 & 1.03 & 167.75 & 176.57 \\
7 & Curv & 3.3465 & 0.6819 & $25.52$ & $0$ & 172.34 & 2.17 & 183.19 & 194.06 \\
 & Curv+Vol & 3.1236 & 0.3955 & $25.52$ & $2.11\times10^{6}$ & 161.66 & 1.04 & 172.51 & 183.38 \\
8 & Curv & 3.0797 & 0.5546 & $2.03\times10^{-5}$ & $0$ & 119.52 & 5.97 & 132.72 & 145.58 \\
 & Curv+Vol & 2.6951 & 0.3725 & $0$ & $1.85$ & 119.60 & 5.92 & 132.80 & 145.66 \\
9 & Curv & 1.9154 & 0.2739 & $1.67\times10^{-5}$ & $0$ & 89.20 & 6.81 & 104.82 & 119.60 \\
 & Curv+Vol & 1.9166 & 0.2739 & $1.67\times10^{-5}$ & $1.66\times10^{-2}$ & 89.22 & 6.80 & 104.84 & 119.63 \\
10 & Curv & 2.2429 & 0.3363 & $1.41\times10^{-3}$ & $0$ & 100.62 & 6.20 & 118.74 & 135.37 \\
& Curv+Vol & 1.7779 & 0.2041 & $1.41\times10^{-5}$ & $1.51$ & 81.84 & 6.94 & 99.96 & 116.59 \\
11 & Curv & 1.9494 & 0.2617 & $1.21\times10^{-3}$ & $0$ & 87.65 & 6.63 & 108.34 & 126.75 \\
 & Curv+Vol & 1.5623 & 0.2249 & $0$ & $1.39\times10^2$ & 72.53 & 6.99 & 93.21 & \textbf{111.62} \\
12 & Curv & 1.9934 & 0.2582 & $1.05\times10^{-3}$ & $0$ & 81.24 & 6.96 & 104.57 & 124.67 \\
 & Curv+Vol & 1.3792 & 0.2428 & $0$ & $1.28\times10^{4}$ & 69.30 & 4.94 & \textbf{92.63} & 112.74 \\
13 & Curv & 1.8864 & 0.5651 & $9.23\times10^{-6}$ & $0$ & 66.72 & 8.59 & 92.78 & 114.50 \\
 & Curv+Vol & 1.3704 & 0.2657 & $9.23\times10^{-6}$ & $1.2\times10^{4}$ & 67.98 & 5.20 & 94.04 & 115.76 \\
14 & Curv & 2.0141 & 0.6842 & $8.19\times10^{-6}$ & $0$ & 66.21 & 8.94 & 95.09 & 118.34 \\
 & Curv+Vol & \textbf{1.3572} & 0.2858 & $8.19\times10^{-6}$ & $1.12\times10^{6}$ & 71.89 & 2.96 & 100.77 & 124.02 \\
15 & Curv & 1.9176 & 0.2825 & $7.31\times10^{-2}$ & $0$ & 87.14 & 6.40 & 118.91 & 143.60 \\
 & Curv+Vol & 1.3765 & 0.3297 & $7.31\times10^{-6}$ & $1.05\times10^{6}$ & 71.59 & 3.13 & 103.37 & 128.06 \\
16 & Curv & 1.7605 & 0.2516 & $6.57\times10^{-2}$ & $0$ & 81.54 & 6.67 & 116.32 & 142.36 \\
 & Curv+Vol & 1.3734 & 0.2627 & $6.57\times10^{-4}$ & $9.94\times10^{5}$ & 72.55 & 2.93 & 107.32 & 133.36 \\
\bottomrule
\end{tabular}
\endgroup
\label{tab:1}
\end{table*}

The degree $n$ and the regularization model are selected through a five-fold cross validation. 
Specifically, the observational sample is randomly divided into $K=5$ approximately equal subsets, hereafter each of them referred to as \emph{fold} $f$, while preserving the representation of the expansion rate residual, CF4 and Keenan observational blocks $d$. 
At each iteration, four subsets are used to fit the Bézier coefficients, whereas the remaining subset is used to evaluate the predictive accuracy of the reconstruction. 
This procedure is repeated five times, so that each observation is used once for validation.

Denoting by $\mathcal V_{f,d}$ the validation indices in observational block $d$, the block-balanced score of that fold is
\begin{equation}
 S_f(n,\boldsymbol\lambda)=\frac{1}{3}
 \sum_{d}
 \frac{1}{|\mathcal V_{f,d}|}
 \sum_{i\in\mathcal V_{f,d}}
 \left[\frac{y_i-(\mathbf X_n\widehat{\boldsymbol\theta}_{-})_i}
 {\sigma_i}\right]^2,
 \label{bezier_cvfold}
\end{equation}
where $\widehat{\boldsymbol\theta}_-$ is obtained without the validation fold. Equal weighting of the three observational blocks means prevents the larger expansion sample from automatically dominating the regularization
selection. The cross validation estimate and fold-based standard error (SE) are
\begin{subequations}
\begin{align}
&\overline S=\frac{1}{K}\sum_{f=1}^K S_f,\\
&\mathrm{SE}(\overline S)=
\frac{\sqrt{\sum_K(S_K-\overline S)^2}}{\sqrt {K(K-1)}}.
\label{bezier_cvse}
\end{align}
\end{subequations}
For each $n$ and each regularization family, the values of $\lambda_{\rm c}$ and $\lambda_{\rm v}$ are selected by minimizing
$\overline S$ over a finite logarithmic grid, scaled by the norms of the respective penalty and weighted design matrices. 

Below, we distinguish several model selection criteria. 
\begin{itemize}
\item[1)] The minimum cross validation criterion selects the combination $(n,\lambda_{\rm c},\lambda_{\rm v})$ yielding the smallest cross validation score. 
\item[2)] The One-SE criterion instead selects the smallest degree whose cross validation score lies within
one estimated SE of the global minimum,
\begin{equation}
 \overline S(n,\boldsymbol\lambda_n^*)
 \leq S_{\min}+\mathrm{SE}_{\min},
 \label{bezier_onese}
\end{equation}
where $\boldsymbol\lambda_n^*$ denotes the optimal regularization hyperparameters for the corresponding degree and model. The One-SE criterion favors parsimony when differences in predictive performance are small.
\item[3)] To complement cross validation, we monitor the
individual $\chi^2$ contributions and the
effective degrees of freedom ${\rm eDoF}=\operatorname{tr}(\mathbf H_n)$,
where 
\begin{equation}
\mathbf H_n=
\mathbf X_w\left(\mathbf X_w^{\mathsf T}\mathbf X_w + \lambda_{\rm c}\mathbf L_n^{\mathsf T}\mathbf L_n + \lambda_{\rm v}\mathbf{\tilde B}_n
\right)^+ \mathbf X_w^{\mathsf T},
\end{equation}
is the hat matrix of the penalized linear estimator.
\item[4)] The AICc and BIC are used to identify the best-performing model. Both criteria are evaluated at the penalized best-fit solutions, adopting the conventional nominal parameter count $p=n-2$, instead of performing at the solutions obtained through unregularized maximum-likelihood estimation.
\end{itemize}

With reference to Table~\ref{tab:1}, the minimum-cross validation configuration is obtained for $n=14$ with curvature+volume regularization, but its advantage over the next orders is marginal: $\overline S_{14}=1.3572$ compared with
$\overline S_{12}=1.3792$ provides a difference of only $0.0220$, much smaller than the fold-based SEs. 
The AICc score instead reaches its minimum at $n=12$ ($\mathrm{AICc}=92.63$), while BIC favors the more parsimonious $n=11$ ($\mathrm{BIC}=111.62$). 
In addition, the $n=14$ solution is associated with substantially stronger volume regularization, a markedly smaller ${\rm eDoF}$ ($\simeq2.96$) and unusually narrow conditional uncertainty bands. We therefore adopt $n=12$ as a fiducial reconstruction, since it combines near-minimum predictive error,  goodness of fit and more stable uncertainty estimates.

\end{document}